\documentclass{article}

\usepackage{microtype}
\usepackage{graphicx}
\usepackage{overpic}
\usepackage{subfigure}
\usepackage{booktabs}
\usepackage{float}
\usepackage{array}
\usepackage{afterpage}
\usepackage{amsmath}
\usepackage{amssymb}
\usepackage{hyperref}
\usepackage{xcolor}
\usepackage{tikz}
\usetikzlibrary{positioning,arrows.meta,decorations.pathreplacing,calc,patterns}
\definecolor{civicblue}{HTML}{3465A4}
\definecolor{civicgray}{HTML}{CFCFCF}
\definecolor{civicorange}{HTML}{E08214}
\definecolor{civicpurple}{HTML}{7B4EA3}
\definecolor{civicteal}{HTML}{4F9D8C}
\usepackage{pgfplots}
\pgfplotsset{compat=1.17}

\usepackage[accepted]{mlsys2025}
\makeatletter
\renewcommand{\mlsys@appearing}{Preprint.}
\makeatother

\makeatletter
\def\paragraph{\@startsection{paragraph}{4}{\z@}{1.5ex plus 0pt minus .2ex}%
  {-1em}{\normalsize\bf}}
\g@addto@macro\normalsize{%
  \abovedisplayskip 10\p@ \@plus\z@ \@minus5\p@
  \belowdisplayskip \abovedisplayskip
  \abovedisplayshortskip \z@ \@plus\z@
  \belowdisplayshortskip 6\p@ \@plus\z@ \@minus3\p@}
\makeatother

\mlsystitlerunning{CIVIC}

\begin{document}

\twocolumn[
\mlsystitle{CIVIC: Checking Index Lowering in Machine Learning Compilers}

\mlsyssetsymbol{equal}{*}

\begin{mlsysauthorlist}
\mlsysauthor{Samarth Narang}{aff1}
\mlsysauthor{Brandon Reagen}{aff2}
\end{mlsysauthorlist}

\mlsysaffiliation{aff1}{NVIDIA, New York, NY, USA}
\mlsysaffiliation{aff2}{New York University, New York, NY, USA}

\mlsyscorrespondingauthor{Samarth Narang}{sanarang@nvidia.com}
\mlsyscorrespondingauthor{Brandon Reagen}{bjr5@nyu.edu}

\mlsyskeywords{compiler correctness, silent miscompilation, MLIR, translation
  validation, index arithmetic, differential testing}

\vskip 0.3in

\begin{abstract}
Indexing errors in ML compilers can select the wrong tensor elements while
preserving types, shapes, and allocation bounds. We present CIVIC, a framework
for checking selected indexing properties at compiler transformation
boundaries. Compiler-specific frontends independently derive expected mappings
from source semantics and express them in the execution coordinates used by the
generated computation. Each frontend records these mappings, domains, access
predicates, and storage layouts in a witness contract, adding expressions
recovered from compiler output when checking generated accesses. A shared
checker uses exact Presburger reasoning to check bounds, coverage, write
uniqueness, and address correspondence over the encoded domains, returning
integer counterexamples for violations. Applying these guarantees to compiler
behavior requires faithful witness construction, which we assess by comparing
CIVIC's verdicts with independent semantic references. Across 300 parameter
configurations from three transformation families, the verdicts agree in every
case. Using the same
checker across four compiler integrations, CIVIC detects 26 bugs in MLIR, five
in XLA, and one in IREE, and reproduces six known TorchInductor bugs.


\end{abstract}
]

\printAffiliationsAndNotice{}

\section{Introduction}
\label{sec:intro}

ML compilers use tiling, vectorization, layout conversion, and sharding to
assign tensor computations to loop iterations, vector lanes, threads, and
devices. As these assignments change, the compiler rewrites the index
expressions and access predicates that determine which tensor elements each
execution point reads or writes. Errors in this correspondence can produce
incorrect results while preserving the expected types and shapes, even when
every access remains within its allocation.

An XLA optimization that combines nested dynamic slices preserves the output shape and stays within the allocation but selects the wrong elements because it fails to preserve slice clamping (Section~\ref{sec:motivation}).

\begin{figure*}[t]
\centering
\begin{overpic}[width=\textwidth]{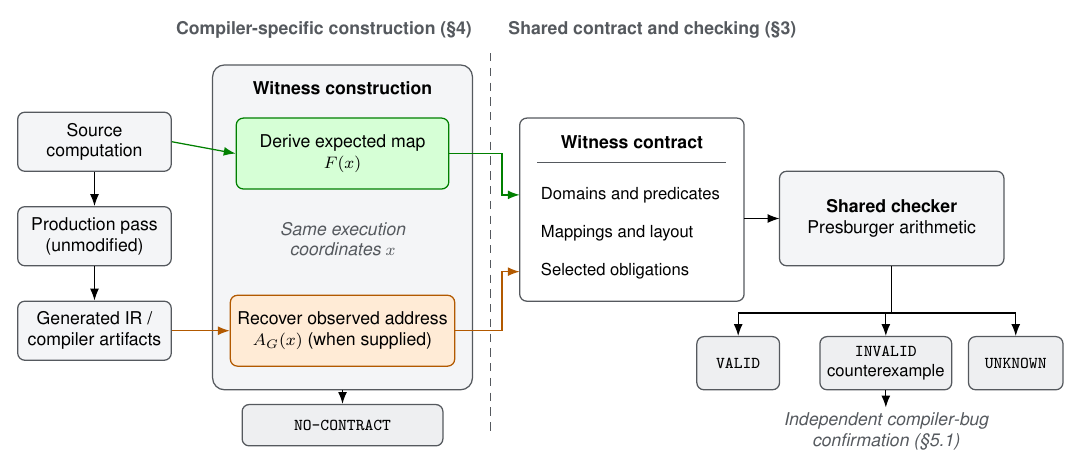}
\put(31.7,81.3){\makebox(0,0)[c]{\hyperref[sec:witness-construction]{\phantom{\rule{38mm}{6mm}}}}}
\put(58.9,69.3){\makebox(0,0)[c]{\hyperref[sec:index-witness]{\phantom{\rule{32mm}{6mm}}}}}
\put(83.3,52.0){\makebox(0,0)[c]{\hyperref[sec:index-witness]{\phantom{\rule{36mm}{14mm}}}}}
\put(82.8,4.0){\makebox(0,0)[c]{\hyperref[sec:eval-confirmation]{\phantom{\rule{46mm}{8mm}}}}}
\end{overpic}
\caption{CIVIC architecture. Compiler-specific frontends construct witnesses
from source semantics and compiler output, and a shared checker evaluates the
selected obligations. Failed construction yields \texttt{NO-CONTRACT}, while an
\texttt{INVALID} verdict requires independent confirmation before supporting a
compiler-bug claim (Section~\ref{sec:eval-confirmation}).}
\label{fig:architecture}
\end{figure*}
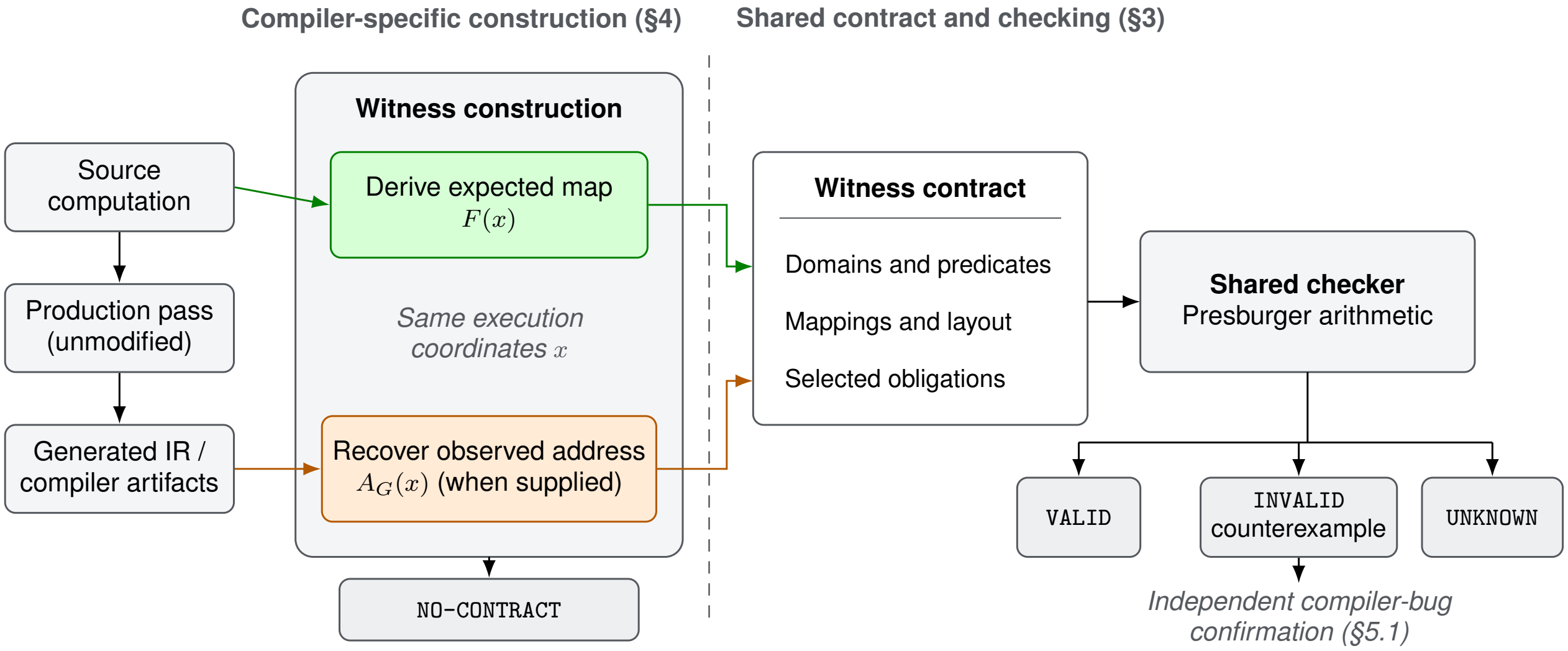

Translation validators such as Alive2~\cite{lopes2021alive2} and
MLIR-TV~\cite{bang2022mlirtv} check transformations within supported
intermediate representations, while \citet{clement2022halide} connect
generated Halide assignments to tensor specifications through
compiler-propagated annotations. Across ML compilers, indexing requirements
appear in different forms, including transformed IR, printed indexing
expressions, and compiler layout objects. These representations nevertheless
share requirements on which tensor elements an execution reaches, whether
required elements are omitted, and whether generated addresses agree with
source semantics.

CIVIC (\emph{Compiler Index Verification with Independent Contracts};
Figure~\ref{fig:architecture}) expresses these requirements through a common
witness contract. Each frontend independently derives the expected mapping
from source semantics in the generated computation's execution coordinates
and supplies the domains, predicates, layouts, and observed expressions needed
by the selected obligations. The shared checker evaluates the resulting
integer relations without modeling the tensor-value computation or executing
the generated program. This separation supports four compiler integrations
while placing responsibility for faithful semantic extraction and
source-to-output correspondence in the frontends.

Across four compiler integrations, CIVIC detects 26 bugs in MLIR, five in XLA,
and one in IREE, and reproduces six known TorchInductor bugs. We assess
frontend fidelity by comparing CIVIC's verdicts with independent semantic
references on 300 parameter configurations from three transformation families,
and by testing its response to controlled changes in compiler output and
witness encodings. We also measure how often CIVIC produces a checkable
contract, the time spent in the checker, and the additional cost of capturing
compiler output and constructing witnesses.

The paper makes the following contributions to checking index transformations
in ML compilers.

\begin{itemize}
  \item A witness contract that relates source regions and expected accesses
    to transformed execution coordinates, allowing one checker to distinguish
    address errors, out-of-bounds accesses, omitted work, and duplicate
    writes.
  \item Compiler-specific frontends that establish correspondence between
    source computations and compiler output and construct witnesses for one
    shared checker. The integrations support native pass audits, saved XLA
    intermediate representations, and TorchInductor capture during compilation
    with checking deferred until compilation returns.
  \item An evaluation across four open-source compilers that independently
    confirms reported bugs, assesses frontend fidelity and sensitivity to
    controlled changes, and measures contract construction rates, checking
    cost, and integration overhead.
\end{itemize}

\section{Motivating Example and Design Requirements}
\label{sec:motivation}

We illustrate CIVIC's approach with a bug in XLA's algebraic simplifier, where
combining nested dynamic slices fails to preserve the source program's indexing
semantics. The source program first extracts nine elements from an 18-element
tensor at a requested start \(p\), then extracts four elements from that result
at a requested start \(q\). Each slice clamps its start to keep its window
within its own input, so output coordinate \(i\), with \(0 \leq i < 4\),
accesses input element

\[
F(i)=\operatorname{clamp}(p,0,9)
     +\operatorname{clamp}(q,0,5)+i.
\]

The first clamp uses \(18-9=9\), while the second uses \(9-4=5\) because it
operates on the nine-element intermediate tensor. The affected simplifier
replaces these two slices with a four-element slice of the original tensor,
using \(18-4=14\) as its upper bound and computing

\[
G(i)=\operatorname{clamp}
     \bigl(q+\operatorname{clamp}(p,0,14),0,14\bigr)+i.
\]

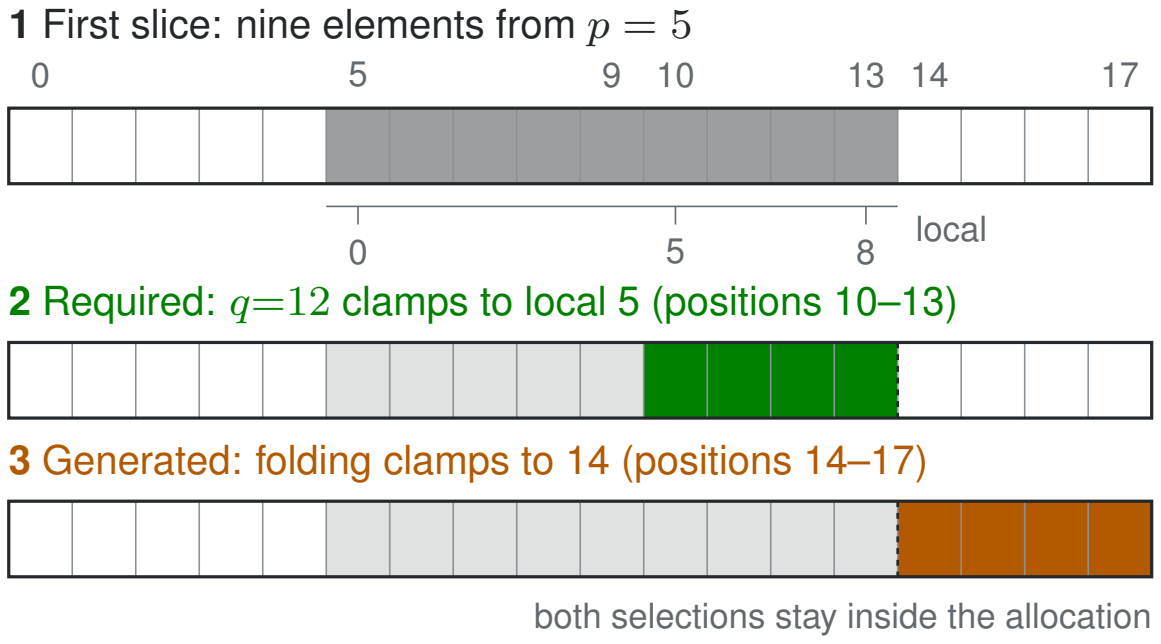
\begin{figure}[t]
\centering
\begingroup
\definecolor{sliceInk}{HTML}{24282B}
\definecolor{sliceMuted}{HTML}{63696D}
\definecolor{sliceGrid}{HTML}{8A9298}
\colorlet{sliceSrc}{green!50!black}
\colorlet{sliceGen}{orange!70!black}
\colorlet{sliceMid}{sliceInk!14}
\begin{tikzpicture}[
  x=1mm,y=-1mm,
  font=\sffamily\fontsize{8bp}{9.5bp}\selectfont,text=sliceInk,
  every node/.style={inner sep=0pt,outer sep=0pt,align=center},
  slice/lab/.style={font=\sffamily\fontsize{7.5bp}{9bp}\selectfont,anchor=west},
  slice/idx/.style={font=\sffamily\fontsize{6.5bp}{8bp}\selectfont,text=sliceMuted},
  slice/note/.style={font=\sffamily\fontsize{6.5bp}{8bp}\selectfont,text=sliceMuted},
  slice/frame/.style={draw=sliceInk,line width=.6bp,line join=miter},
  slice/rule/.style={draw=sliceGrid,line width=.3bp},
]
\path[use as bounding box] (0,0) rectangle (79,43.5);

\def\cellw{4.2}
\def\xi#1{2+\cellw*#1}

\foreach \i in {0,5,9,10,13,14,17} {
  \node[slice/idx] at ({\xi{\i}+2.1},6.3) {\i};
}

\foreach \ytop/\lo/\hi/\col in {8.5/5/13/sliceInk!45, 24/10/13/sliceSrc, 34.5/14/17/sliceGen} {
  \fill[sliceMid] ({\xi{5}},\ytop) rectangle ({\xi{14}},{\ytop+5});
  \foreach \i in {0,...,17} {
    \pgfmathparse{(\i>=\lo) && (\i<=\hi) ? 1 : 0}
    \ifnum\pgfmathresult=1
      \fill[\col] ({\xi{\i}},\ytop) rectangle ++(\cellw,5);
    \fi
  }
  \foreach \i in {1,...,17} {
    \draw[slice/rule] ({\xi{\i}},\ytop) -- ++(0,5);
  }
  \draw[slice/frame] (2,\ytop) rectangle ({\xi{18}},{\ytop+5});
}

\draw[slice/rule,draw=sliceMuted] ({\xi{5}},15) -- ({\xi{14}},15);
\foreach \j in {0,5,8} {
  \pgfmathsetmacro{\lx}{\xi{5}+\cellw*\j+2.1}
  \draw[slice/rule,draw=sliceMuted] (\lx,15) -- (\lx,16.2);
  \node[slice/idx] at (\lx,18) {\j};
}
\node[slice/note,anchor=west] at ({\xi{14}+1.2},16.5) {local};

\foreach \a/\b in {24/29, 34.5/39.5} {
  \draw[dashed,dash pattern=on 1.1bp off 1.1bp,draw=sliceInk,line width=.5bp]
    ({\xi{14}},\a) -- ({\xi{14}},\b);
}

\node[slice/lab] at (2,3.2)
  {\textbf{1} First slice: nine elements from $p=5$};
\node[slice/lab,text=sliceSrc] at (2,21.5)
  {\textbf{2} Required: $q{=}12$ clamps to local 5 (positions 10--13)};
\node[slice/lab,text=sliceGen] at (2,32)
  {\textbf{3} Generated: folding clamps to 14 (positions 14--17)};
\node[slice/note,anchor=east] at (77.6,42.3)
  {both selections stay inside the allocation};
\end{tikzpicture}
\endgroup
\caption{Nested-slice bug in XLA at \(p=5\) and \(q=12\). The second slice
should select positions 10--13 within the shaded intermediate tensor, but
faulty folding selects 14--17. Both selections remain within the original
allocation, so allocation-bounds checks cannot detect the error.}
\label{fig:motivating-bug}
\end{figure}

For \(p=5\) and \(q=12\), the source selects elements 10 through 13 after
clamping \(q\) to 5, while the simplified program selects elements 14 through
17 (Figure~\ref{fig:motivating-bug}). Both programs return four elements and
keep every access within the 18-element allocation, so shape and
allocation-bounds checks do not detect this change in element selection.

To check this transformation, CIVIC compares \(F(i)\), the input index required
by the source operations, with \(G(i)\), the input index selected by the
generated program. Its frontend derives \(F\) independently from the source
slice semantics and recovers \(G\) from the production simplifier's output.
With \(p=5\) and \(q=12\), the checker reports a mismatch at \(i=3\), where the
generated program selects element 17 although the source requires element 13.
We confirm that this indexing error produces incorrect outputs on both CPU and
GPU by comparing the program's results with an independent reference.

\label{sec:requirements}
This comparison requires the frontend to associate source and generated
accesses from the same transformation instance and express their mappings in
common execution coordinates. Transformations that also change iteration
domains, access predicates, or write ownership require further checks, which
Section~\ref{sec:index-witness} defines as separate obligations in the witness
contract.

\section{The Index Witness Contract}
\label{sec:index-witness}

A \emph{witness contract} combines an index witness with the obligations
selected by the frontend for the shared checker to evaluate. The witness
records the source and execution domains, expected mapping, access predicate,
and storage information needed by those obligations. The frontend derives the
expected mapping from source semantics and supplies an observed expression when
checking correspondence with compiler output. Figure~\ref{fig:architecture}
shows where the contract sits between the two.

\paragraph{Witness representation.}
\label{sec:witness-representation}
An index witness connects positions in the generated computation to
elements of the source tensor. Lowering can change the coordinates used to
describe these positions. For example, tiling replaces a single tensor
index with a tile index and a position within that tile. The witness
records these two coordinate spaces as the logical source domain
\(S\subseteq\mathbb{Z}^{r}\) and the generated execution domain
\(E\subseteq\mathbb{Z}^{n}\). When coverage is selected, \(S\) denotes the
logical region that the audited computation is required to reach, which need
not be the entire tensor.

The frontend derives \(F : E \to \mathbb{Z}^{r}\) from source semantics, with
\(F(x)\) specifying the logical tensor coordinate expected at execution point
\(x\). In a partially filled tile, some execution points map outside the
tensor, and a guard or mask determines which accesses execute. The witness
records this condition as a predicate \(P(x)\), taken to be true for an
unguarded access, and defines the enabled domain
\(D=\{x\in E\mid P(x)\}\).

The storage layout maps the expected logical coordinate \(F(x)\) to a location
in memory. The witness records this layout as a base element offset \(o\) and
constant element strides \(s_0,\ldots,s_{r-1}\), which determine the expected
element address

\[
A_F(x)=o+\sum_{k=0}^{r-1}s_kF_k(x),
\]

where \(F_k(x)\) is coordinate \(k\) of \(F(x)\).

The witness also records the allocation extent \(N\), measured in elements, so
the checker can determine whether the expected address \(A_F(x)\) lies within
the allocation. To check a generated memory access, the frontend recovers the
expression \(A_G(x)\) for its element address from compiler output. CIVIC then
checks whether \(A_G(x)=A_F(x)\) for every enabled execution point \(x\in D\),
comparing the address computed by the generated code with the address required
by the source mapping and storage layout.

The frontend also records whether the access is a read or a write and selects
the obligations appropriate to the audited transformation. These choices
determine whether the checker requires write uniqueness, under which distinct
enabled execution points must write to distinct logical destinations.

\paragraph{Correctness obligations.}
\label{sec:obligations}
Logical bounds keep enabled accesses within the source region \(S\), while
coverage ensures that they reach every element of that region. Together, these
properties establish \(F(D)=S\), where \(F(D)\) is the set of logical elements
reached by enabled accesses, without restricting how often an element is
accessed.

That distinction matters when several execution points must access the same
element. If lanes 0 and 1 must both read element 7, a mask that disables lane 1
leaves \(F(D)\) unchanged but removes a required read. When the source requires
an access at every point with \(F(x)\in S\), \emph{mask completeness} requires
the generated mask to enable exactly those points. The frontend supplies the
predicate \(P(x)\) extracted from that mask.

For writes, the transformation may additionally require each logical
destination to be written at most once. Write uniqueness enforces this
requirement within a single witness, without comparing physical addresses or
separate store sites. Reads and reduction updates omit this obligation because
they permit repeated accesses to an element.

The pointwise conditions below apply to every enabled point \(x\in D\). Write
uniqueness also considers a second point \(x'\in D\), and its condition applies
to every pair.

\begin{center}
{\small\setlength{\tabcolsep}{3pt}
\begin{tabular}{@{}lll@{}}
\toprule
Label & Obligation & Required condition \\
\midrule
Log.  & Logical bounds         & $F(D)\subseteq S$ \\
Cov.  & Coverage               & $S\subseteq F(D)$ \\
Uniq. & Write uniqueness       & $F(x)=F(x')\implies x=x'$ \\
Phys. & Physical bounds        & $0\le A_F(x)<N$ \\
Addr. & Address correspondence & $A_G(x)=A_F(x)$ \\
Mask  & Mask completeness      & $D=\{x\in E\mid F(x)\in S\}$ \\
\bottomrule
\end{tabular}}
\end{center}

The frontend selects a checking mode using the combinations below, whose labels
refer to the preceding conditions. A \texttt{VALID} verdict establishes only
the obligations selected by that mode over the encoded domain.

\begin{center}
{\footnotesize\setlength{\tabcolsep}{2.5pt}
\begin{tabular}{@{}lcccccc@{}}
\toprule
Mode & Log. & Cov. & Uniq. & Phys. & Addr. & Mask \\
\midrule
\texttt{address}          & ---        & ---        & ---                    & ---        & \checkmark       & ---        \\
\texttt{in\_bounds}       & \checkmark & ---        & ---                    & ---        & ---              & ---        \\
\texttt{mask}             & \checkmark & ---        & ---                    & ---        & ---              & \checkmark \\
\texttt{physical\_bounds} & ---        & ---        & ---                    & \checkmark & \checkmark$^{*}$ & ---        \\
\texttt{full}             & \checkmark & \checkmark & \checkmark$^{\dagger}$ & \checkmark & \checkmark$^{*}$ & ---        \\
\bottomrule
\end{tabular}

\smallskip
\parbox{\columnwidth}{\raggedright $^{*}$Address correspondence is checked only
when the witness supplies \(A_G\).\quad $^{\dagger}$Write uniqueness is checked
only for writes.}}
\end{center}

Physical bounds constrain the expected address \(A_F(x)\), while address
correspondence establishes that the generated address \(A_G(x)\) uses the same
location. Together, they show that generated accesses follow the specified
layout and stay within the allocation; without \(A_G\), the bounds guarantee
applies only to the expected address. Numerical correctness, synchronization,
and reduction semantics remain outside the contract, as discussed in
Section~\ref{sec:limitations}.

\paragraph{Exact checking.}
\label{sec:exact-checking}
CIVIC checks each selected obligation by searching for an integer
counterexample using MLIR's Presburger library~\cite{pitchanathan2022fpl}. The
checker first represents the expected mapping as a relation \(R\), pairing each
enabled execution point \(x\) with the logical coordinate \(y=F(x)\) that it is
expected to access,

\[
R=\{(x,y)\mid x\in D\land y=F(x)\}.
\]

For each selected obligation, the checker constructs a separate relation
containing the integer assignments that violate it. An empty violation relation
establishes that the obligation holds throughout the encoded domain, while an
integer point in a nonempty relation provides a counterexample.

The bounds queries look for enabled accesses whose logical coordinates lie
outside \(S\) or whose expected storage addresses lie outside \([0,N)\). To
check coverage, the checker forms the set \(F(D)\) of logical elements reached
by at least one enabled execution point. A logical coordinate \(y\) belongs to
this set exactly when \(R\) contains a pair \((x,y)\) for some \(x\in D\). The
difference \(S\setminus F(D)\) identifies required elements for which no such
execution point exists. Write uniqueness retains the association between
execution points and logical elements, pairing entries \((x,y)\) and
\((x',y)\) that share the same logical coordinate. Adding the condition
\(x\ne x'\) makes each solution identify two distinct execution points writing
to the same element.

For address correspondence, the checker forms the difference
\(\Delta(x)=A_G(x)-A_F(x)\) between the generated and expected addresses. Since
the addresses are integers, they differ exactly when \(\Delta(x)\ge1\) or
\(\Delta(x)\le-1\), so the checker searches for enabled points satisfying
either condition. Before reporting a counterexample for any obligation, CIVIC
verifies that its integer coordinates satisfy the corresponding violation
relation.

These checks use Presburger arithmetic, which supports affine expressions
together with floor division and remainder by constant divisors, but reasons
over mathematical integers. The frontend must therefore preserve the compiler's
integer widths, cast behavior, overflow behavior, and division rounding when
constructing the witness. For example, a cast to a narrower integer type can
change a value by discarding its high bits. The frontend can treat the cast as
leaving the value unchanged only when range analysis proves that every possible
input fits in the narrower type.

For piecewise mappings such as clamps, the frontend records each expected and generated expression with the condition under which it applies. It constructs address and logical-bounds witnesses over the intersection of each pair of conditions, so both expressions describe the same execution points.

The frontend must provide enough cases to cover every required execution, since
the checker evaluates only the cases it receives and does not verify that none
are missing. The checker also does not check coverage or write uniqueness
across cases.

\paragraph{Verdicts and scope.}
\label{sec:verdicts}
CIVIC returns \texttt{VALID} when the selected obligations hold throughout the
encoded domain and \texttt{INVALID} with a counterexample when an obligation
fails. When the checker cannot resolve an obligation, it returns
\texttt{UNKNOWN}, while the frontend records \texttt{NO-CONTRACT} when it cannot
construct the required witness. We report fixed-input and symbolic results
separately because they establish guarantees over different sets of parameter
values.

For audits that produce several witnesses, we give \texttt{UNKNOWN} precedence
over other checker outcomes and otherwise report \texttt{INVALID} if any witness
fails or \texttt{VALID} if all pass. We record construction failures and runs
without checker verdicts separately, so a combined \texttt{VALID} result covers
only the witnesses checked.

These guarantees rely on the source specification, frontend, checker, and
Presburger library, with the frontend responsible for preserving the
computation's mappings, domains, and arithmetic. Since the checker does not
validate that extraction, we independently confirm reported violations before
counting compiler bugs (Section~\ref{sec:eval-confirmation}).

\section{Witness Construction}
\label{sec:witness-construction}

\subsection{Capturing the Transformation Boundary}
\label{sec:transformation-boundary}

The MLIR and IREE frontends keep the original code and run the production
compiler pass on a copy, using its production options. Before running the pass,
they label selected operations so they can find the corresponding operations in
the transformed code. This preserves the source code for deriving the expected
accesses and the transformed code for recovering the generated accesses.

Three IREE integrations can add a helper call to the clone to expose how the pass rewrites indices. The materialize-encoding integration can also supply target information required by an embedded encoding resolver. These additions change the pass input while preserving the loop bounds, steps, and mapping attributes used by the audit.

A pass may duplicate or remove operations, so the frontend must check how the
marked source operations relate to the transformed code. It uses numbered
markers or lists of identifiers when it needs to distinguish several marked
operations or generated copies. It then checks that the number of matches
agrees with what the transformation should produce, accounting for copies
introduced by unrolling and operations removed during cleanup. When the
correspondence also depends on the surrounding loops, the frontend checks their
structure. Missing required matches, unexpected copies, or an incompatible loop
structure cause the frontend to report \texttt{NO-CONTRACT}.

The XLA frontend matches instructions by name across saved snapshots of XLA's
intermediate representation (HLO). It rejects duplicate names that would make
this association ambiguous and retains both the source operations and the
indexing expressions produced by the compiler. The TorchInductor frontend
captures compiler objects directly during compilation, so it can construct
witnesses from those objects without matching names across saved snapshots.

\subsection{Deriving and Observing Accesses}
\label{sec:access-construction}

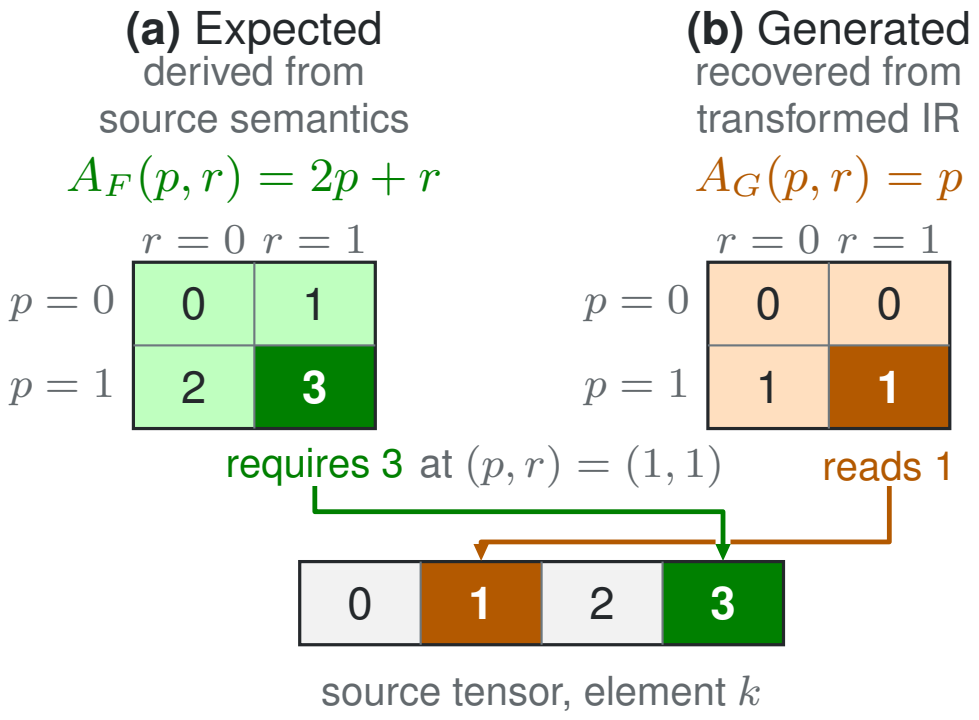
\begin{figure}[t]
\centering
\begingroup
\definecolor{wcInk}{HTML}{24282B}
\definecolor{wcMuted}{HTML}{63696D}
\definecolor{wcGrid}{HTML}{6D777E}
\colorlet{wcSrc}{green!50!black}
\colorlet{wcSrcFill}{green!25}
\colorlet{wcGen}{orange!70!black}
\colorlet{wcGenFill}{orange!25}
\begin{tikzpicture}[
  x=1mm,y=-1mm,
  font=\sffamily\fontsize{8.5bp}{10bp}\selectfont,text=wcInk,
  every node/.style={inner sep=0pt,outer sep=0pt,align=center},
  wc/note/.style={font=\sffamily\fontsize{7.5bp}{8.8bp}\selectfont,text=wcMuted},
  wc/tag/.style={font=\sffamily\fontsize{7.5bp}{8.8bp}\selectfont},
  wc/cell/.style={rectangle,minimum width=8mm,minimum height=5.5mm,
    draw=none,font=\sffamily\fontsize{8.5bp}{10bp}\selectfont},
  wc/em/.style={wc/cell,text=white,
    font=\sffamily\bfseries\fontsize{8.5bp}{10bp}\selectfont},
  wc/idx/.style={font=\sffamily\fontsize{7.5bp}{8.8bp}\selectfont,text=wcMuted},
  wc/frame/.style={draw=wcInk,line width=.6bp,line join=miter},
  wc/rule/.style={draw=wcGrid,line width=.4bp},
  wc/map/.style={line width=.9bp,line cap=butt,line join=round,
    -{Triangle[length=3.3bp,width=2.6bp]}},
]
\path[use as bounding box] (2,1) rectangle (67,49);

\node at (19,3.5) {\textbf{(a)} Expected};
\node at (57,3.5) {\textbf{(b)} Generated};
\node[wc/note] at (19,7.6) {derived from\\source semantics};
\node[wc/note] at (57,7.6) {recovered from\\transformed IR};
\node[text=wcSrc,font=\fontsize{9bp}{10.5bp}\selectfont] at (19,13.2)
  {$A_F(p,r)=2p+r$};
\node[text=wcGen,font=\fontsize{9bp}{10.5bp}\selectfont] at (57,13.2)
  {$A_G(p,r)=p$};

\foreach \c/\x in {0/15,1/23} {
  \node[wc/idx] at (\x,17.2) {$r=\c$};
  \node[wc/idx] at ({\x+38},17.2) {$r=\c$};
}
\foreach \p/\y in {0/21.45,1/26.95} {
  \node[wc/idx,anchor=east] at (9.8,\y) {$p=\p$};
  \node[wc/idx,anchor=east] at (47.8,\y) {$p=\p$};
}
\foreach \p/\y in {0/21.45,1/26.95} {
  \foreach \r/\x in {0/15,1/23} {
    \pgfmathtruncatemacro{\fv}{2*\p+\r}
    \ifnum\numexpr2*\p+\r\relax=3
      \node[wc/em,fill=wcSrc] at (\x,\y)      {\fv};
      \node[wc/em,fill=wcGen] at ({\x+38},\y) {\p};
    \else
      \node[wc/cell,fill=wcSrcFill] at (\x,\y)      {\fv};
      \node[wc/cell,fill=wcGenFill] at ({\x+38},\y) {\p};
    \fi
  }
}
\foreach \start in {11,49} {
  \draw[wc/frame] (\start,18.7) rectangle ++(16,11);
  \draw[wc/rule] ({\start+8},18.7) -- ++(0,11);
  \draw[wc/rule] (\start,24.2) -- ++(16,0);
}

\node[wc/tag,text=wcSrc] at (23,32.2) {requires 3};
\node[wc/tag,text=wcGen] at (61,32.2) {reads 1};
\node[wc/note] at (40,32.2) {at $(p,r)=(1,1)$};

\foreach \k/\x in {0/26,1/34,2/42,3/50} {
  \ifnum\k=3
    \node[wc/em,fill=wcSrc] at (\x,41.25) {\k};
  \else\ifnum\k=1
    \node[wc/em,fill=wcGen] at (\x,41.25) {\k};
  \else
    \node[wc/cell,fill=black!5] at (\x,41.25) {\k};
  \fi\fi
}
\draw[wc/frame] (22,38.5) rectangle (54,44);
\foreach \x in {30,38,46} {\draw[wc/rule] (\x,38.5) -- ++(0,5.5);}
\node[wc/note] at (38,47.2) {source tensor, element $k$};

\draw[wc/map,draw=wcGen]
  (61,33.5) -- (61,37.2) -- (34,37.2) -- (34,38.5);
\draw[white,line width=2.8bp] (50,36.2) -- (50,38.2);
\draw[wc/map,draw=wcSrc]
  (23,33.5) -- (23,35.2) -- (50,35.2) -- (50,38.5);
\end{tikzpicture}
\endgroup
\caption{Witness construction for split reduction
(Section~\ref{sec:access-construction}). CIVIC derives the expected address
\(2p+r\) from the source access and recovers the generated address \(p\) from
transformed IR. At \((p,r)=(1,1)\), these select elements 3 and 1,
respectively, yielding \texttt{INVALID}.}
\label{fig:split-reduction}
\end{figure}

In Figure~\ref{fig:split-reduction}, the transformation splits a four-element
reduction into two groups of two elements, using \(p\) to identify a group and
\(r\) to identify an element within it. Both indices range from zero to one, so
the source element at \((p,r)\) is \(k=2p+r\). The frontend derives the
expected mapping \(F(p,r)=2p+r\) from this split and the original access,
independently of the transformed code.

Because the tensor uses consecutive storage beginning at offset zero, the
expected address is \(A_F(p,r)=2p+r\), while the frontend extracts
\(A_G(p,r)=p\) from the generated code. At \((p,r)=(1,1)\), the source requires
element 3 but the generated computation reads element 1, so CIVIC reports an
address-correspondence violation even though both addresses remain in bounds.
Deriving the expected address from the generated expression would instead
compare \(p\) with itself and miss the bug.

The MLIR and IREE frontends recover address expressions by tracing the
arithmetic that computes each memory access's indices. They express the address
and any condition controlling the access in terms of constants and execution
coordinates, such as loop indices and thread identifiers. The XLA frontend
reads indexing expressions already printed by the compiler, while the
TorchInductor frontend reads live compiler objects, including layouts and
rewritten index expressions. All four frontends must preserve the compiler's
arithmetic behavior in the expressions they encode, as described in
Section~\ref{sec:exact-checking}.

\subsection{Integrating Compiler Frontends}
\label{sec:frontend-integration}

All four frontends use the same witness format and 636-line checker. MLIR and IREE invoke it within their audit tools, while XLA and TorchInductor serialize witnesses for checking. XLA processes saved compiler output; TorchInductor records information during compilation and checks it after compilation returns.

\begin{table*}[t]
\centering
\small
\setlength{\tabcolsep}{4pt}
\begin{tabular}{@{}p{2.4cm}p{5.0cm}p{9.2cm}@{}}
\toprule
Frontend or check group & Information used & What CIVIC checks \\
\midrule
MLIR & Indices and access conditions in transformed IR; for scalar state, exit
values encoded as a one-point address claim & Address correspondence, bounds,
mask completeness, coverage, and write uniqueness \\[2pt]
IREE & Indexing expressions from the audited transformation & Address
correspondence and bounds \\[2pt]
XLA & Indexing expressions printed by the compiler & Address correspondence,
bounds, and mask completeness \\[2pt]
Inductor algebra & Two symbolic forms of an indexing expression & Equality
under the frontend's arithmetic interpretation \\[2pt]
Inductor layout & Source and compiler-produced layouts & Whether the produced
layout gives the expected indexing, together with bounds checks \\[2pt]
Inductor index expressions & An input expression and the compiler's returned
rewrite & Expression equality and bounds \\[2pt]
Inductor predicates & Compiler structure or emitted source text & Whether a
structural or textual test passes, with its result encoded as address
equality \\[2pt]
Inductor extents & Source and generated extents & Bounds, coverage, and write
uniqueness; the address query compares identity-shaped expressions that are
equal by construction. \\[2pt]
Inductor printing & Printed index expressions and copied expected addresses &
Printing syntax for floor division and remainder in \texttt{index\_to\_str}.
Copied-address equality holds automatically. \\
\bottomrule
\end{tabular}
\caption{Information and checks used by CIVIC's frontends. Each row summarizes
a group of implementations, and individual witnesses may select subsets of the
listed properties. Coverage and write uniqueness use concrete parameters, while
address, bounds, and mask checks may retain constrained runtime variables. The appendix provides further details
on frontend capabilities and restrictions.}
\label{tab:capability}
\end{table*}

Supporting another transformation expressible by the contract requires a
frontend to derive its expected indexing, recover the relevant compiler output,
and establish their correspondence in common execution coordinates. The shared
checker then applies the existing obligations to the resulting witness.
Table~\ref{tab:capability} summarizes the information used by the evaluated
frontends and the properties they check. When a frontend cannot establish the
required correspondence or represent the necessary ranges, layouts, allocation
sizes, or arithmetic, it reports \texttt{NO-CONTRACT}.

\section{Evaluation}
\label{sec:eval}
We evaluate CIVIC across MLIR, XLA, IREE, and TorchInductor, examining the compiler bugs it detects, the fidelity of its frontends, and the applicability and cost of checking. We also run witness construction and checking without GPU access to assess whether CIVIC can audit retained compiler artifacts when the target accelerator is unavailable.

\subsection{Evaluation Methodology}
\label{sec:eval-confirmation}

We construct witnesses from executions of production compiler passes or from saved compiler output, keeping each witness associated with the transformation it describes. For each \texttt{INVALID} result, we examine the source computation, the witness, and the corresponding compiler output to determine whether the violation reflects a compiler bug or an error in witness construction. We include a finding in the bug count only after independently confirming the incorrect behavior, and count several failing cases as one bug only when the evidence shows that they arise from the same compiler defect.

We confirm 11 of the 26 MLIR bugs by comparing the transformed computation's output with an independent reference, while the compiler's verifier rejects the generated IR in one further case. For the remaining 14, we establish the error by comparing the generated operations and index expressions with the applicable specification. For each reported bug, we record the compiler revision tested and the evidence used to confirm the error.

We use GPT 5.6 Sol agents to develop the frontends and Claude Fable 5 agents to guide review and adversarial testing. An incorrectly constructed witness can hide a compiler bug or cause CIVIC to report a violation in correct code, so we evaluate frontend accuracy separately in Section~\ref{sec:encoder-validation}.

\subsection{Compiler Bugs Detected}
\label{sec:eval-bugs}
\label{sec:eval-results}

CIVIC detects 26 confirmed bugs in MLIR, five in XLA, and one in IREE, and reproduces six previously reported TorchInductor bugs (Table~\ref{tab:confirmed-bugs}). Our searches found no prior upstream report for 27 of the 32 MLIR, XLA, and IREE bugs, while the remaining five correspond to known issues or earlier fix attempts. The evaluation also led to 36 filed issues, including 13 with identified fixes merged upstream and one additional issue that no longer reproduces on the tested prerelease build.

For the previously reported TorchInductor bugs, CIVIC identifies the violated indexing obligation and provides a counterexample that characterizes the failure. In one CPU loop-splitting bug, the transformation partitions a \(3\times50\) output region using integer division but fails to handle the remainder, producing only 135 of the 150 required writes. When we run only the bounds checks on this witness, CIVIC returns \texttt{VALID} because the represented writes stay within bounds, even though 15 output elements remain unwritten. Coverage additionally requires every output element to receive a write, so it detects the omission and returns \texttt{INVALID}. The appendix reports comparisons across checking modes for this case and two MLIR bugs.

\subsection{Frontend Validation}
\label{sec:encoder-validation}

We assess witness construction through independent semantic references, instruction specifications, controlled changes to compiler artifacts and encodings, and historical-bug replays. These experiments test whether frontends preserve the required indexing information and whether the selected obligations expose violations represented in a witness.

We first evaluate 100 parameter configurations for each of three programs covering SCF loop peeling, XLA slice/update-slice, and XLA reduce-window. We choose parameter configurations not used during frontend development and keep the frontend implementations fixed during evaluation. The appendix records the corrections to input construction and capture parsing made while establishing the comparison. For SCF, we execute the transformed loop and compare its iteration sequence with the source loop. For XLA, we enumerate the captured index calculation's domain and compare each selected tensor element with the element required by the source operation. All 300 configurations produce witnesses, and every verdict agrees with the independent reference. CIVIC accepts the 66 SCF configurations with matching iteration sequences and rejects the 34 that execute extra iterations, while all 200 XLA configurations agree with source semantics and receive \texttt{VALID}.

\begin{table}[t]
\centering\small\setlength{\tabcolsep}{3pt}
\begin{tabular}{@{}lrrr>{\raggedright\arraybackslash}p{3.0cm}@{}}
\toprule
Compiler & Bugs & Prior & New & Violated obligations \\
\midrule
MLIR & 26 & 4 & 22 & logical 13, address 11, coverage 5 \\
XLA & 5 & 1 & 4 & address 4, mask 1, logical 1 \\
IREE & 1 & 0 & 1 & address 1 \\
TorchInductor & 6 & 6 & 0 & coverage 2, logical 2, physical 2 \\
\midrule
Total & 38 & 11 & 27 & \\
\bottomrule
\end{tabular}
\caption{Confirmed compiler bugs, counted once per root cause, with \emph{Prior}
indicating an earlier upstream report or fix attempt and \emph{New} indicating
that our search found neither. We show the three most frequent violated
obligations for each compiler, whose counts overlap when a bug violates more
than one obligation. Address violations include scalar-state equalities
encoded as one-point address claims.}
\label{tab:confirmed-bugs}
\end{table}

We also check GPU mappings against PTX ISA 9.0~\cite{nvidia2025ptx}, which specifies which tensor elements each thread accesses and how those elements are arranged in its registers. All 20 matrix-instruction mappings and six \texttt{ldmatrix} address mappings we evaluate agree with the specification for every supported thread and register.

After these reference comparisons, we deliberately alter the encodings and test whether our evaluation inputs expose the changes. These mutation tests revealed that address correspondence could still hold for indices outside the source region, leaving violations undetected when the witness omitted logical-bounds checks. We added those checks and repeated each mutation experiment using its existing inputs. For XLA, the fraction of mutations changing a \texttt{VALID} baseline to another outcome increased from 60.2\% to 95.5\%; every change we observed was \texttt{INVALID}. TorchInductor counts only mutations producing \texttt{INVALID}, and that fraction increased from 86.3\% to 90.8\%.

We test whether the frontends faithfully capture indexing changes using 24 configurations across six XLA templates and 16 across four TorchInductor view forms. For each configuration, we retain the original compiler output and create two variants, one equivalent and one with an indexing error, as established by an independent reference against the unchanged source operation. We modify XLA's printed index expressions or TorchInductor's returned view objects before witness construction.

CIVIC returns \texttt{VALID} for all original and equivalent versions and \texttt{INVALID} for all 40 versions with confirmed indexing errors. Independent checks also confirm the reported mismatches against the modified compiler output. The TorchInductor errors remain within the backing allocation, so detecting them requires checking which element an access selects rather than whether its address is in bounds. For all 72 XLA versions, we additionally compare the witness's execution domain and both mappings with the independent reference, finding agreement throughout. The appendix describes the controls and distinguishes the original test plan from revisions to inputs and fault-injection procedures made after initial results were inspected.

Earlier development testing exposed an error in the XLA frontend's treatment of 32-bit integer arithmetic. It encoded these values as though they could grow without overflowing. For inputs that cause overflow, the witness and the generated code could therefore compute different indices from the same inputs. The submitted frontend declines any region whose arithmetic can leave the 32-bit range over its admitted domain, bounding every intermediate rather than only the input symbols, and continues to check nearby regions in which no intermediate can wrap.

Lastly, we replay historical compiler bugs by removing their fixes and rerunning the same audited inputs with the frontends and selected checks unchanged. In IREE, six of seven experiments change from \texttt{VALID} to \texttt{INVALID}, with independent checks of the compiler output confirming the corresponding errors on those same inputs. The remaining experiment produces an unsupported form, for which the frontend reports \texttt{NO-CONTRACT}. The frontends were developed with knowledge of these defects, so these replays assess detection on known cases.

This method also revealed a limitation of the XLA replay experiments, whose captured index expressions did not expose the historical bugs. Removing the fixes changed the printed formulas, but those formulas still computed the same indices under the frontend's floor-division interpretation, so CIVIC returned \texttt{VALID} in both cases. The appendix also documents frontend failures found during development and the resulting repairs or restrictions, including a false \texttt{VALID} that the revised frontend avoids by declining the affected cases.

\subsection{Applicability}
\label{sec:eval-applicability}

\begin{figure*}[t]
\centering
\begingroup
\definecolor{appInk}{HTML}{24282B}
\definecolor{appMuted}{HTML}{63696D}
\def\bx{50}
\def\bw{78}
\begin{tikzpicture}[
  x=1mm,y=-1mm,
  every node/.style={align=center,inner sep=0pt,outer sep=0pt},
  app/head/.style={font=\sffamily\fontsize{7.5bp}{9bp}\selectfont,text=appInk},
  app/pct/.style={font=\sffamily\fontsize{7bp}{8.4bp}\selectfont},
  app/note/.style={font=\sffamily\fontsize{7.2bp}{8.6bp}\selectfont,text=appInk},
  app/tick/.style={draw=appMuted,line width=.35pt},
]
\path[use as bounding box] (0,2) rectangle (171,67);

\newcommand{\approw}[4]{%
  \fill[civicblue]
    ({\bx},{#1-3}) rectangle ({\bx+\bw*#2/100},{#1+3});
  \fill[civicgray]
    ({\bx+\bw*#2/100},{#1-3}) rectangle ({\bx+\bw*(#2+#3)/100},{#1+3});
  \draw[draw=appInk,line width=.4pt]
    ({\bx},{#1-3}) rectangle ({\bx+\bw},{#1+3});
  \node[app/pct,text=white] at ({\bx+\bw*#2/200},#1)
    {\pgfmathprintnumber[fixed,fixed zerofill,precision=1]{#2}\%};
  \node[app/pct,text=appInk] at ({\bx+\bw*(2*#2+#3)/200},#1)
    {\pgfmathprintnumber[fixed,fixed zerofill,precision=1]{#3}\%};
  \node[app/note,anchor=west] at (131,#1) {#4};
}
\tikzset{
  app/nm/.style={anchor=east,font=\sffamily\fontsize{8.5bp}{10bp}\selectfont,
    text=appInk},
  app/un/.style={anchor=east,align=right,
    font=\sffamily\fontsize{7bp}{8.8bp}\selectfont,text=appMuted},
}

\approw{19}{73.418}{21.519}{8 pass failures}
\approw{30}{87.9}{12.0}{1 harness unresolved}
\approw{41}{57.038}{42.842}{8 pass failures}
\approw{52}{76.538}{23.462}{}
\node[app/note,anchor=west,text=appMuted] at (131,52) {none};

\node[app/nm] at (47,17.5) {MLIR};
\node[app/un] at (47,20.5) {158 transformation stages};
\node[app/nm] at (47,28.5) {XLA};
\node[app/un] at (47,31.5) {1,000 fusion output instructions};
\node[app/nm] at (47,39.5) {IREE};
\node[app/un] at (47,42.5) {6,699 audit invocations};
\node[app/nm] at (47,50.5) {TorchInductor};
\node[app/un] at (47,53.5) {1,951,123 records};

\node[app/head] at ({\bx+\bw*73.418/200},11.5) {\texttt{VALID} or \texttt{INVALID}};
\node[app/head] at ({\bx+\bw*(2*73.418+21.519)/200},11.5) {\texttt{NO-CONTRACT}};
\node[app/head,anchor=west] at (131,11.5) {Recorded separately};

\draw[app/tick] ({\bx},57.5) -- ({\bx+\bw},57.5);
\foreach \p in {0,25,50,75,100} {
  \draw[app/tick] ({\bx+\bw*\p/100},57.5) -- ({\bx+\bw*\p/100},59.1);
  \node[font=\sffamily\fontsize{7bp}{8.4bp}\selectfont,text=appMuted]
    at ({\bx+\bw*\p/100},61.5) {\p};
}
\node[app/head] at ({\bx+\bw/2},65.2) {Share of sampled units (\%)};
\end{tikzpicture}
\endgroup
\caption{Applicability within each corpus, using the sampling units
shown. \texttt{VALID} and \texttt{INVALID} indicate resolved checks;
\texttt{NO-CONTRACT} indicates that no witness was constructed. Unfilled portions
represent compiler failures or unresolved harness outcomes. Sampling
differences prevent direct comparison across compilers.}
\label{fig:applicability}
\end{figure*}
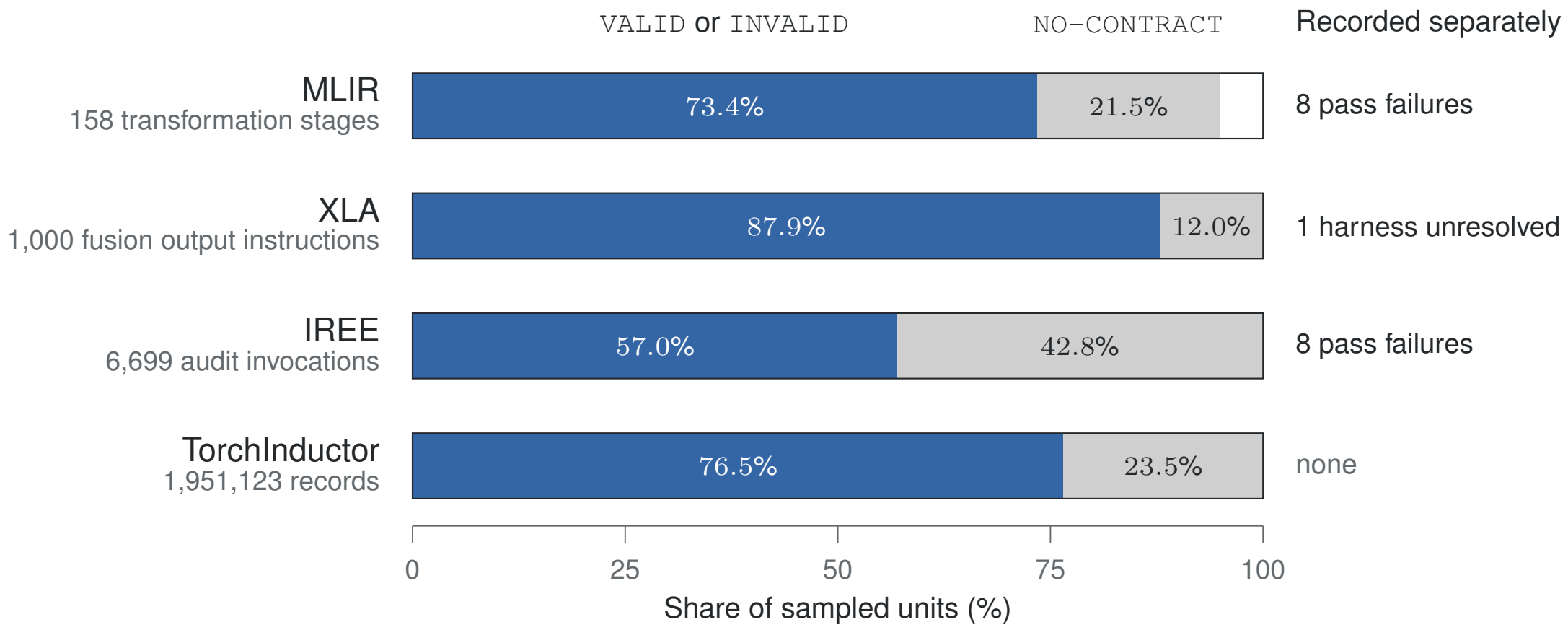

Figure~\ref{fig:applicability} reports \texttt{VALID} or \texttt{INVALID} verdicts, \texttt{NO-CONTRACT} outcomes, compiler failures, and unresolved harness outcomes for each corpus, using the counting units described below.

We draw the MLIR and IREE inputs from existing compiler tests, supplementing MLIR's regression suite with generated programs that vary rank, divisibility, and vectorization. We count each selected MLIR transformation stage separately. For IREE, compiling 199 end-to-end tests for CUDA and CPU yields 1,317 dispatch sources,\footnote{An IREE dispatch is a unit of work executed on a target device; its dispatch source is the corresponding compiler IR.} on which we perform 6,699 audit invocations. The XLA corpus comes from compiled JAX programs, where we collect the output instruction of each fused computation for which the compiler prints an indexing map. We retain all selected cases, including compiler failures and cases where the frontend cannot construct a witness.

The TorchInductor frontend captures information during compilation for comparisons and additional bounds checks, so a single compilation can contribute many records. Across 22,161 compilation cases, we collect 1,951,123 records covering the different checks described in Table~\ref{tab:capability}. Table~\ref{tab:inductor-populations} groups the records from the 12,000-program seeded campaign by kind of check and reports how many receive \texttt{VALID} or \texttt{INVALID}.

\begin{table}[t]
\centering
\small
\setlength{\tabcolsep}{3pt}
\begin{tabular}{@{}>{\raggedright\arraybackslash}p{4.0cm}rr@{}}
\toprule
Kind of record & Total & \texttt{VALID} or \\
                & records & \texttt{INVALID} \\
\midrule
Compiler-produced layouts & 32,720 & 30,728 \\
Compiler-returned index expressions & 115,700 & 86,420 \\
Structural or textual tests & 89,124 & 67,030 \\
Copied address expressions\textsuperscript{*} & 30,520 & 19,382 \\
Algebraic rewrites & 835,545 & 608,337 \\
Coverage and bounds & 20,492 & 17,602 \\
Additional logical-bounds checks & 81,276 & 62,392 \\
\midrule
Total & 1,205,377 & 891,891 \\
\bottomrule
\end{tabular}

{\footnotesize\raggedright\textsuperscript{*}For copied address expressions,
address equality holds by construction.\par}

\caption{TorchInductor records from the 12,000-program seeded campaign,
grouped by construction. The final column counts records receiving
\texttt{VALID} or \texttt{INVALID}. Additional logical-bounds checks produce
separate records associated with other checks, so the total does not count
independent memory accesses. All 16 \texttt{INVALID} outcomes are
logical-bounds violations in companion records, corresponding to one
previously reported storage-bounds bug.}
\label{tab:inductor-populations}
\end{table}

%

In the IREE and TorchInductor corpora, the checker resolves every constructed witness as \texttt{VALID} or \texttt{INVALID}, while the frontends report \texttt{NO-CONTRACT} for 42.8\% of IREE audit invocations and 23.5\% of TorchInductor records. These rates include cases where the audited transformation does not occur as well as cases where it occurs but the frontend cannot construct a witness.

Construction can fail when the frontend cannot recover an index range, represent the relevant arithmetic, or establish correspondence between source and generated operations. For example, the XLA frontend declines runtime-dependent index definitions that it cannot encode, while a narrowing cast can prevent construction when the frontend cannot represent its effect on the index value. The appendix describes these restrictions and reports the reasons retained for the analyzed cases.

\subsection{Checking Cost}
\label{sec:eval-cost}

We time individual obligations on witnesses from the MLIR census, excluding witness construction, parsing, and process startup. Address correspondence and bounds checks remain below 0.3~ms at the 95th percentile, while write uniqueness takes 16.5~ms at that percentile. Coverage varies more widely across witnesses, with a median of 3.0~ms and a 95th-percentile time of 182.7~ms.

In a separate comparison on identical witness queries, Presburger has lower decision times for bounds and address correspondence, while Z3 is faster for coverage and write uniqueness; the appendix reports the protocol and full results.

\subsection{Integration Cost}
\label{sec:eval-integration-cost}

We measure the cost of using CIVIC through each frontend, including witness construction and checker invocation. The experiments run on an AMD Ryzen 7 7800X3D host, with compiler revisions and measurement protocols reported in the appendix.

For TorchInductor, we compare compilation with and without CIVIC recording the compiler information needed for its checks. Each run starts with fresh compilation caches, and we measure elapsed time from creation of the \texttt{torch.compile} wrapper until the first compiled call returns, covering both compilation and the initial execution.

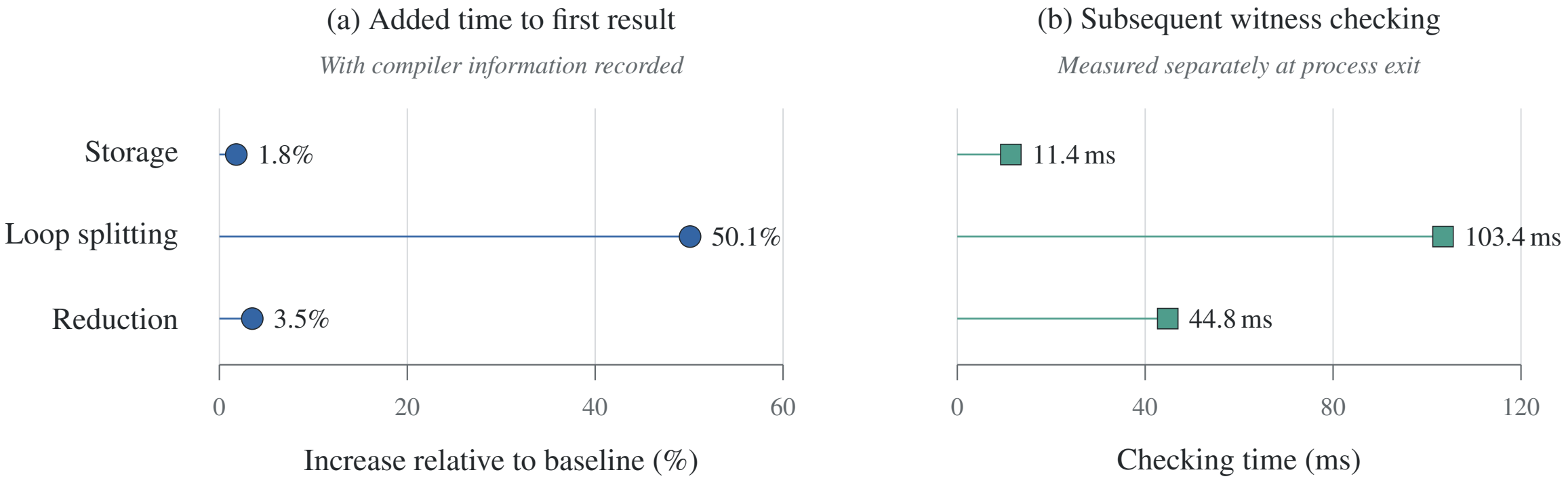
\begin{figure*}[t]
\centering
\begingroup
\definecolor{icInk}{HTML}{24282B}
\definecolor{icMuted}{HTML}{63696D}
\definecolor{icGrid}{HTML}{D4D7DA}
\begin{tikzpicture}[
  x=1mm,y=-1mm,
  every node/.style={align=center,inner sep=0pt,outer sep=0pt},
  ic/title/.style={font=\fontsize{8.5bp}{10bp}\selectfont,text=icInk},
  ic/sub/.style={font=\fontsize{7bp}{8.4bp}\selectfont\itshape,text=icMuted},
  ic/row/.style={font=\fontsize{8.5bp}{10bp}\selectfont,text=icInk,anchor=east},
  ic/val/.style={font=\fontsize{7.5bp}{9bp}\selectfont,text=icInk,anchor=west},
  ic/tick/.style={font=\fontsize{7bp}{8.4bp}\selectfont,text=icMuted},
  ic/axis/.style={draw=icMuted,line width=.4pt},
  ic/grid/.style={draw=icGrid,line width=.35pt},
  ic/stem/.style={line width=.5pt},
]
\path[use as bounding box] (0,0) rectangle (171,51);

\def\rA{18} \def\rB{26} \def\rC{34}
\def\pA{30} \def\pB{102} \def\sw{55}

\node[ic/row] at (26,\rA) {Storage};
\node[ic/row] at (26,\rB) {Loop splitting};
\node[ic/row] at (26,\rC) {Reduction};

\node[ic/title] at ({\pA+\sw/2},5)   {(a) Added time to first result};
\node[ic/sub]   at ({\pA+\sw/2},9.5) {With compiler information recorded};
\foreach \v in {0,20,40,60} {
  \draw[ic/grid] ({\pA+\sw*\v/60},13.5) -- ({\pA+\sw*\v/60},38.5);
  \draw[ic/axis] ({\pA+\sw*\v/60},38.5) -- ({\pA+\sw*\v/60},40);
  \node[ic/tick] at ({\pA+\sw*\v/60},42.6) {\v};
}
\draw[ic/axis] ({\pA},38.5) -- ({\pA+\sw},38.5);
\foreach \y/\v/\lab in {\rA/1.8/{1.8\%}, \rB/50.1/{50.1\%}, \rC/3.5/{3.5\%}} {
  \draw[ic/stem,draw=civicblue] ({\pA},\y) -- ({\pA+\sw*\v/60},\y);
  \fill[civicblue] ({\pA+\sw*\v/60},\y) circle (1.05mm);
  \draw[draw=icInk,line width=.3pt] ({\pA+\sw*\v/60},\y) circle (1.05mm);
  \node[ic/val] at ({\pA+\sw*\v/60+2.1},\y) {\lab};
}
\node[ic/title] at ({\pA+\sw/2},48) {Increase relative to baseline (\%)};

\node[ic/title] at ({\pB+\sw/2},5)   {(b) Subsequent witness checking};
\node[ic/sub]   at ({\pB+\sw/2},9.5) {Measured separately at process exit};
\foreach \v in {0,40,80,120} {
  \draw[ic/grid] ({\pB+\sw*\v/120},13.5) -- ({\pB+\sw*\v/120},38.5);
  \draw[ic/axis] ({\pB+\sw*\v/120},38.5) -- ({\pB+\sw*\v/120},40);
  \node[ic/tick] at ({\pB+\sw*\v/120},42.6) {\v};
}
\draw[ic/axis] ({\pB},38.5) -- ({\pB+\sw},38.5);
\foreach \y/\v/\lab in {\rA/11.4/{11.4\,ms}, \rB/103.4/{103.4\,ms}, \rC/44.8/{44.8\,ms}} {
  \draw[ic/stem,draw=civicteal] ({\pB},\y) -- ({\pB+\sw*\v/120},\y);
  \fill[civicteal] ({\pB+\sw*\v/120-1.0},{\y-1.0}) rectangle ({\pB+\sw*\v/120+1.0},{\y+1.0});
  \draw[draw=icInk,line width=.3pt]
    ({\pB+\sw*\v/120-1.0},{\y-1.0}) rectangle ({\pB+\sw*\v/120+1.0},{\y+1.0});
  \node[ic/val] at ({\pB+\sw*\v/120+2.1},\y) {\lab};
}
\node[ic/title] at ({\pB+\sw/2},48) {Checking time (ms)};
\end{tikzpicture}
\endgroup
\caption{CIVIC's effect on the time to the first compiled result (left) and
the subsequent witness-checking time (right) for three TorchInductor
workloads. Each point is the median over 15 retained trials. In (a) the percentage is
that median increase divided by the program's median baseline time to first
result, not a median of per-trial ratios; the appendix reports the spread and
the differing convention used for the native audit tools.}
\label{fig:integration-cost}
\end{figure*}

Figure~\ref{fig:integration-cost} separates the additional time incurred while recording this information from the cost of checking the resulting witnesses afterward. Recording increases the time to the first result by 1.8--50.1\% across the tested configurations. The largest increase occurs in the loop-splitting workload, which takes \(5.51\)~s longer than the baseline, while checking its witnesses separately at process exit takes \(103.4\)~ms.

%

For MLIR and IREE, we compare complete audit-tool runs with the production-pass tool, including startup and parsing in both measurements. We collect 20 paired trials for each of eight configurations per compiler. Across the pooled audit-to-reference time ratios, the median increases are 15.5\% for MLIR and 6.3\% for IREE. Median audit times for individual configurations range from \(8.9\) to \(15.7\)~ms for MLIR and from \(10.5\) to \(44.6\)~ms for IREE, with the largest IREE relative cost reaching \(3.98\) times its reference time.

For XLA, we measure offline processing of five saved HLO inputs, including witness construction and checker invocation but excluding the compilation that produced them. The per-input median processing times range from \(7.79\) to \(68.34\)~ms, with a median of \(8.42\)~ms across the five inputs.

\section{Discussion and Limitations}
\label{sec:discussion}
\label{sec:limitations}

CIVIC checks indexing over the encoded execution domain without executing generated code, allowing developers to inspect captured transformations when the target accelerator is unavailable. We tested this capability with an XeGPU audit and two XLA nested-slice audits in a sandbox without GPU device access, with each run constructing and checking witnesses from retained source or compiler artifacts. The runs reproduced the XeGPU violations and the XLA verdicts at the recorded parameter values, while tracing showed that the audit processes opened no GPU devices or GPU runtime libraries.

The guarantees concern selected indexing obligations and depend on faithful frontend construction. They exclude numerical correctness, synchronization, and reduction semantics. Mask completeness additionally assumes that every in-bounds access is required, an assumption the MLIR frontend does not verify. A violation therefore supports a compiler-bug claim only after we establish that the omitted access was required. XLA ownership checks apply to the recorded device assignment and do not establish correctness for other tensor partitions.

LLMs can help compiler engineers extend CIVIC's frontends by drafting semantic encodings and tests, as in our development workflow, while the shared checker evaluates the resulting witnesses. These encodings require the independent semantic checks and adversarial testing described in Section~\ref{sec:encoder-validation}, because incorrect mappings or domains can conceal bugs or produce unreachable counterexamples even when checking is exact. An industrial compiler team also runs CIVIC automatically in weekly audits of two internal production ML compilers, checking its frontends against current compiler revisions. CIVIC has reported 42 and 12 findings on these compilers, respectively, which we report separately from the open-source evaluation.

\section{Related Work}
\label{sec:related}

\paragraph{Translation validation.}
Alive2~\cite{lopes2021alive2} checks LLVM refinement using SMT with bounded
loop reasoning, while MLIR-TV~\cite{bang2022mlirtv} encodes supported MLIR
operations in SMT and HEC~\cite{yin2025hec} uses equality saturation.
\citet{clement2022halide} combine affine and SMT reasoning with
compiler-propagated annotations to check access coverage and value correctness
in Halide. CIVIC's frontends independently derive expected mappings from source
semantics and recover generated accesses, expressing selected indexing
obligations through a common contract that supports checking across compiler
representations.

CIVIC's MLIR audits construct witnesses by running a production pass, whereas
MLIR-TV checks a supplied source/output pair. On the convolution-to-im2col
test, MLIR-TV validated its stored target but could not encode the current
pass output checked by CIVIC. CIVIC also declined dynamic-subview tests; the
appendix explains why no tested pair received conclusive verdicts from both. Halide's validator requires annotated Halide IR, so using it on
our MLIR and XLA outputs would require translating them into that form and
validating the translation.

\paragraph{Polyhedral and layout reasoning.}
\citet{verdoolaege2012affine} check equivalence of static affine programs
through dependence graphs, while \citet{bhaskaracharya2025layouts} model CuTe
and Triton layouts as integer relations. CIVIC uses integer relations to
connect source requirements with transformed accesses, distinguishing bounds,
coverage, write uniqueness, and address correspondence.

\paragraph{Verified compilation and scheduling.}
\citet{courant2021polyhedral} and \citet{liu2024verifiedtensor} verify
polyhedral code generation and tensor-language lowering, respectively.
Loopy~\cite{namjoshi2016loopy} and Exo~\cite{ikarashi2022exo} check loop and
scheduling transformations. CIVIC checks selected properties of outputs from
existing production passes, conditional on frontend fidelity.

\paragraph{Accelerator and GPU verification.}
\citet{melchert2025translation} and BOLT~\cite{gaonkar2026bolt} validate
compiler mappings to accelerators. GPUVerify~\cite{betts2012gpuverify} checks
races and barrier divergence, Volta~\cite{driscoll2025volta} checks
equivalence for a supported class of GPU kernels, and
RESOLVE~\cite{gargary2026resolve} combines testing, reduction, and proof.
CIVIC focuses on indexing at compiler boundaries, leaving synchronization and
numerical equivalence outside its contract.

\paragraph{Tensor rewrite verification.}
TensorRight~\cite{arora2025tensorright} and
TensorEgg~\cite{kothari2026tensoregg} verify tensor rewrite rules across
supported parameter spaces. CIVIC checks the indexing of a particular
transformation instance over its encoded domain.

\paragraph{Compiler testing.}
Tzer~\cite{liu2022tzer} mutates IR and pass sequences,
NNSmith~\cite{liu2023nnsmith} generates programs for differential testing, and
WhiteFox~\cite{yang2024whitefox} generates optimization-triggering programs
using LLMs. CIVIC checks selected indexing obligations without executing the
generated computation, while independent confirmation determines whether a
violation reflects a compiler defect.

\section{Conclusion}
\label{sec:conclusion}

CIVIC expresses selected indexing requirements through a common witness contract across four compiler integrations. Compiler-specific frontends connect source semantics to transformed indexing, allowing one shared checker to evaluate these requirements without executing the generated computation. The evaluation reports 38 confirmed compiler bugs and agreement with semantic references across 300 configurations, supporting static indexing checks combined with frontend validation.

\bibliography{references}
\bibliographystyle{mlsys2025}

\section*{AI Usage Disclosure}

We used generative AI tools to assist with implementation, experimental design
and analysis, literature search, and manuscript preparation. GPT 5.6 Sol
agents assisted with frontend development and experimental code, while Claude
Fable 5 agents assisted with review and adversarial testing. We also used
ChatGPT to discuss design choices, identify related work, plan experiments,
and draft and revise text throughout the manuscript. Code assistance included
compiler-specific frontends, experimental harnesses, tests, and reference
implementations, together with debugging and interpretation of experimental
failures.

\clearpage
\appendix
\renewcommand{\topfraction}{0.9}
\renewcommand{\dbltopfraction}{0.9}
\renewcommand{\bottomfraction}{0.8}
\renewcommand{\textfraction}{0.07}
\renewcommand{\floatpagefraction}{0.85}
\renewcommand{\dblfloatpagefraction}{0.85}
\setcounter{topnumber}{3}
\setcounter{bottomnumber}{2}
\setcounter{totalnumber}{5}
\setcounter{table}{0}
\renewcommand{\thetable}{A\arabic{table}}
\renewcommand{\theHtable}{A\arabic{table}}

\section*{Appendix}
This appendix provides the experimental details supporting the evaluation of
CIVIC. It describes frontend capabilities and restrictions, validation
procedures, comparisons across checking modes and with execution and MLIR-TV,
the audits run without GPU access, applicability corpora, measurement
protocols, the comparison of checking backends, and upstream reporting status,
together with the detailed results referenced in the main text. Tables numbered
A1 onward belong to this appendix.

\section{Frontend Capabilities and Restrictions}
\label{app:capability}

\begin{table*}[t]
\centering
\small
\setlength{\tabcolsep}{4pt}
\begin{tabular}{@{}>{\raggedright\arraybackslash}p{2.6cm}>{\raggedright\arraybackslash}p{7.3cm}>{\raggedright\arraybackslash}p{6.1cm}@{}}
\toprule
Frontend or check group & Supported representation and checks & Restrictions \\
\midrule
MLIR (77 lanes) & Indices and access conditions traced through arithmetic to
loop induction variables and thread identifiers; for scalar state, exit values
encoded as a one-point address claim. Address correspondence, bounds, mask
completeness, coverage, and write uniqueness. & Narrowing casts;
\texttt{divsi} or \texttt{remsi} with a dividend not provably non-negative;
ambiguous association. \\[3pt]
IREE (18 lanes) & Indexing expressions recovered from the transformed clone,
re-found by markers. Address correspondence with in-bounds companions. &
Three implementations can add a helper call before running the pass, and the
materialize-encoding implementation can also supply target information. The
evaluated paths require static layouts and support only the indexing forms
listed for each implementation. \\[3pt]
XLA (12 implementations) & Indexing expressions printed by the compiler as an
\texttt{IndexingMap}. Address correspondence with in-bounds companions, and
mask completeness on the SPMD owner-mask lane. Runtime starts are retained as
constrained variables over printed ranges. & Arithmetic that can leave s32
over the admitted domain; width-changing bitcasts; unparseable maps. \\[3pt]
Inductor algebra & Two symbolic forms of an indexing expression, compared for
equality under the frontend's arithmetic interpretation over a declared box. &
Equality under that interpretation only. A \texttt{VALID} result is not a
claim about the emitted Triton or C++. \\[3pt]
Inductor layout & The compiler-produced layout against the source layout, with
bounds checks. & Requires a provably non-negative \texttt{ModularIndexing}
base and intermediates within the kernel's index width. \\[3pt]
Inductor index expressions & The compiler's returned expression against its
input, with bounds checks. & As for layouts. \\[3pt]
Inductor predicates & A structural or textual test, with its result encoded
through address equality. & The address comparison records the test's outcome;
it is not an independent address recovery. \\[3pt]
Inductor extents & Source and generated extents over real loop ranges from the
compiler: bounds, coverage, and write uniqueness. & The accompanying address
query compares identity-shaped expressions, which are equal by construction.
\\[3pt]
Inductor printing & Printed index expressions for floor division and remainder
in \texttt{index\_to\_str}, against copied expected addresses. &
Copied-address equality holds automatically; the substantive check is the
emitted spelling. \\
\bottomrule
\end{tabular}
\caption{Frontend capabilities and restrictions on the evaluated paths.
Individual witnesses select subsets of the listed checks; coverage and write
uniqueness use concrete parameter values.}
\label{tab:capability-full}
\end{table*}

Table~\ref{tab:capability-full} lists each evaluated frontend or check group
with the representation it supports and the restrictions on its evaluated
paths. Capability the checker has but no evaluated frontend uses is excluded
from the table. In particular, the checker accepts parameters as separate symbols, but no
evaluated frontend combines that representation with coverage or write
uniqueness, so no reported result rests on it.
\section{Frontend Validation}
\label{app:validation}

\paragraph{Configuration selection.}
Before collecting results, we fix each family's candidate population in a
manifest and select 100 configurations by ordering the \texttt{sha256} hashes
of their configuration keys. Table~\ref{tab:selection} records the parameter
sets, population sizes, and manifests for these experiments. The SCF grid
contains 180 unique \((\textit{lb},\textit{ub},\textit{step})\) triples, of
which two were used during development and are excluded, leaving 178
candidates. Five additional development configurations have lower bounds
outside the grid and therefore never enter the candidate population. In both
XLA families, the frontend and the independent reference process the same
captured compiler artifact, with the reference computing its results without
calling the frontend.

\begin{table*}[t]
\centering
\small
\setlength{\tabcolsep}{4pt}
\begin{tabular}{@{}>{\raggedright\arraybackslash}p{2.2cm}>{\raggedright\arraybackslash}p{6.6cm}rrr>{\raggedright\arraybackslash}p{3.0cm}@{}}
\toprule
Family & Parameter sets & \shortstack{Unique\\candidates} & \shortstack{Excl.\\dev.} & Selected & Manifest \\
\midrule
SCF peeling & \(\textit{lb}\in\{-9,-1,0,1,7\}\); \(\textit{step}\in\{1,2,3,4,8\}\);
\(\textit{ub}-\textit{lb}\in\{-\textit{step},-1,0,1,\textit{step}-1,\textit{step},\textit{step}+1,2\,\textit{step}+1\}\)
& 180 & 2 & 100 & \texttt{scf-peeling-} \texttt{manifest.json} \newline \texttt{49a313ec} \\[3pt]
XLA slice/ update-slice & operand \(\in\{(9,5),(13,5),(8,4),(16,6)\}\); update
\(\in\{(3,5),(5,5),(2,4),(4,6),(1,5)\}\); per-dimension starts covering
negative, zero, last valid, and beyond-bound values & 600 & 1 & 100 &
\texttt{dus-manifest} \texttt{.json} \newline \texttt{753fa822} \\[3pt]
XLA reduce-window & input \(\in\{(10,8),(12,6),(7,5),(16,4)\}\); window
\(\in\{1,\dots,5\}\); stride \(\in\{1,\dots,4\}\); pad \(\in\{0,1,2\}\)
& 239 & 0 & 100 & \texttt{rw-manifest} \texttt{.json} \newline
\texttt{2fed04bb} \\
\bottomrule
\end{tabular}
\caption{Fresh-configuration populations. Candidates are unique parameter
tuples after deduplication; \emph{Excl.\ dev.} counts configurations used
during development that fall inside the population and are removed. Selection
keys are \texttt{scf-peeling:lb:ub:step},
\texttt{dus:operand:update:start}, and \texttt{rw:(input,window,stride,pad)}.
The manifest column gives the frozen file and the first eight hexadecimal
digits of its \texttt{sha256}.}
\label{tab:selection}
\end{table*}

Comparison is exhaustive over the enumerated domain rather than sampled: SCF
enumerates every induction value and the XLA families enumerate every point of
the printed domain. Configurations whose iteration count would exceed the
harness's recording capacity of 64 entries are excluded when the population is
generated, rather than truncated during the run, so no retained configuration
is compared over a partial domain.

\paragraph{Harness corrections.}
We corrected two harness errors before producing the reported results. In the
SCF experiment, the execution and audit arms initially used different
representations of the loop bounds, which caused the compiler to take
different transformation paths. We reran both arms using the same program form
and pass options. In the reduce-window experiment, the capture parser failed
to recognize maps without a symbol list when the window extent was one;
correcting the parser recovered those maps. Neither correction changed the
frontend implementation or the selected parameter configurations, and all 100
configurations in each affected family were rerun.

We compare 22 matrix-instruction mapping cases and six \texttt{ldmatrix}
address mappings against PTX ISA 9.0. For each supported case, we enumerate
all 32 lanes and every register position defined by the operand type. Twenty
matrix-instruction cases and all six \texttt{ldmatrix} mappings agree with the
specification throughout these domains. The evaluated MLIR interface rejects
the BF16 A- and B-operand cases before returning a mapping, so we classify
those two cases as unsupported rather than as mismatches.

The 22 cases are \texttt{m16n8k16} for f16, bf16, and f32 accumulators;
\texttt{m16n8k4} and \texttt{m16n8k8} for tf32; the f64 form; and the i8 and
i4 integer forms.

\paragraph{Where mutations are applied.}
The mutation experiments alter different stages of witness construction. MLIR
mutations change the frontend's expected derivation, IREE and TorchInductor
mutations change extracted values or observed expressions, and XLA mutations
change witness fields directly. Each experiment therefore exercises the
checking path downstream of its mutation site. We evaluate extraction
separately by modifying captured compiler output while leaving the expected
mapping unchanged. Mutations alter domain bounds, arithmetic signs, operand
order, and offsets; the MLIR experiments require a rebuild before the tests
are rerun.

\paragraph{What counts as a detected change.}
The harnesses do not share a kill criterion, so their rates are not
comparable and we report no combined total. \texttt{mutate\_lanes.py}
compares the tuple of full per-witness diagnostic lines;
\texttt{gate0\_mutations.py} compares verdict and counterexamples separately;
\texttt{audit\_xla\_mutations.py} compares the verdict against its baseline
mode; and \texttt{stage5b\_mutations.py} marks a mutation killed when the run
yields any \texttt{INVALID}. The last criterion counts an outcome rather than
a transition, so it is sound only if the unmutated run did not already produce
\texttt{INVALID}.

\paragraph{Why logical-bounds companions were added.}
The initial experiments revealed that several frontends recorded the source
tensor's logical bounds but requested only address correspondence. Expected
and observed addresses can agree even when both refer to an element outside
those bounds, so changing the source domain left the selected check
unaffected. We added companion logical-bounds witnesses for transformations
that require every enabled access to remain within the source domain, without
changing the shared checker. The paragraphs below give each campaign's rate
before and after that change, against its own denominator and criterion.

\paragraph{XLA.}
For XLA, all 37 baseline runs return \texttt{VALID}. After adding
logical-bounds checks, 84 of 88 mutations change the verdict to
\texttt{INVALID}, giving a verdict-change rate of 95.5\%, up from 60.2\% over
the same mutations before the change. Although the harness also counts
changes to \texttt{NO-CONTRACT} or \texttt{UNKNOWN}, neither outcome occurs in
this campaign.

\paragraph{TorchInductor.}
TorchInductor uses a different criterion, counting mutations whose runs
produce \texttt{INVALID}. The recorded summary reports 119 such outcomes among
131 mutations, or 90.8\%, up from 86.3\% before the change. The per-run
records for this campaign were not retained, so its baseline outcomes cannot
be rechecked. A separate retained campaign records valid baselines for all
twelve tested obligations, with no \texttt{INVALID} in any baseline run, but
does not establish the baselines of the 131-mutation campaign.

\paragraph{Additional mutation results.}
In IREE, 146 mutations change the verdict from \texttt{VALID} to
\texttt{INVALID}, while two cause witness construction to return
\texttt{NO-CONTRACT}. Of these two, one changes a previously \texttt{VALID}
outcome and the other changes a previously \texttt{INVALID} outcome.

In MLIR, 59 surviving mutations affect resolver branches that the tested passes
never invoke, so they leave witness construction unchanged on this corpus. For
example, replacing subtraction with addition in an arithmetic resolver has no
effect when the pass supplies its access relation through composed affine maps,
bypassing that resolver.

\paragraph{Structural validation of captured artifacts.}
A separate batch tests witness construction on program structures used neither
in development nor in the fresh-configuration study above. Six XLA templates
supply 24 configurations and four TorchInductor source-view forms supply 16.
Each configuration is evaluated in three versions: the original compiler
output, an equivalent version computing the same indices by a different
expression, and an incorrect version carrying a single-operator indexing
error. The XLA versions alter the printed index expression after capture. The
TorchInductor versions alter the object returned by
\texttt{ExpandView.create} through a test-only wrapper installed before the
frontend's hook, so the frontend captures the altered object through its own
extraction path; neither the expected derivation nor the witness is edited.
Three MLIR SCF templates supply a further 12 configurations evaluated as
originals only, because the audit pass clone-runs the production pass and
builds the witness in one invocation, leaving no capture boundary at which
generated IR can be altered without a test-only hook.
Table~\ref{tab:structural} gives the outcomes.

\begin{table}[ht]
\centering
\small
\setlength{\tabcolsep}{3pt}
\begin{tabular}{@{}>{\raggedright\arraybackslash}p{2.3cm}>{\raggedright\arraybackslash}p{2.2cm}>{\raggedright\arraybackslash}p{1.5cm}>{\raggedright\arraybackslash}p{1.5cm}@{}}
\toprule
Population & Original & Equivalent & Incorrect \\
\midrule
XLA, six templates and 24 configurations & 24 \texttt{VALID} & 24 \texttt{VALID} & 24 \texttt{INVALID} \\[3pt]
TorchInductor, four view forms and 16 configurations & 16 \texttt{VALID} & 16 \texttt{VALID} & 16 \texttt{INVALID} \\[3pt]
SCF, three templates and 12 configurations & 3 \texttt{VALID}, 1 \texttt{INVALID}, 8 \texttt{NO-CONTRACT} & Not evaluated & Not evaluated \\
\bottomrule
\end{tabular}
\caption{Additional frontend-validation results. XLA and TorchInductor
variants modify captured compiler artifacts before witness construction, with
independent references confirming equivalence or an indexing error. The SCF
experiment evaluates original compiler outputs only. Injected faults are
validation controls and do not contribute to the compiler-bug totals.}
\label{tab:structural}
\end{table}

Beyond verdict agreement we record the following. For XLA, the witness's
execution domain, expected mapping, and observed mapping each agree with the
independent reference in all 72 variants, and all 24 incorrect variants yield
a counterexample at an execution point the enumerated domain reaches. For
TorchInductor, the intended compiler hook ran and a witness was constructed in
all 48 variants with no declines; the altered object reached the capture point
in all 32 modified variants; and the counterexample agrees with the altered
object's mapping in all 16 incorrect variants. For SCF, the eight declines are
correct outcomes rather than failures: three configurations have ranges the
pass divides exactly, leaving no partial tail to peel, and five have empty or
reversed ranges. The single \texttt{INVALID} is a reversed range with a
positive step, whose source loop runs zero iterations while the audit emits
two witnesses for a live generated loop. That is the empty-source-range defect
class already represented in the bug totals, reproduced here in a structure of
two sibling loops with distinct store sites rather than in the single-loop
template.

\paragraph{Revisions to this batch.}
Three changes to the test inputs and the fault-injection procedure are
recorded, with the initial outcomes retained in the artifact. Two XLA
templates were changed from tuple-rooted to chained forms \emph{before} the
population was frozen and before any outcome existed, because the capture
interface emits maps only for a root instruction's operands; the frozen
manifest records the chained configurations. The three SCF templates were
rewritten \emph{after} their first run, which declined all 12 configurations
because arithmetic-wrapped loop bounds leave the write index not statically
evaluable; the parameter configurations are unchanged but the programs are
not, so those 12 rows are a revised population. The TorchInductor fault
operator was corrected \emph{after} its first run: \texttt{ExpandView.create}
returns a reinterpreted view for one of the four forms, which the frontend
reads through its layout strides rather than its reindexer, so that form's
four incorrect variants were initially unaltered controls whose \texttt{VALID}
outcomes were correct for an unaltered object rather than missed detections.
Three further corrections were to the harness and left the tested programs
unchanged: an operand selector that read a scalar start rather than the sliced
operand, a reachability check that parsed integers out of a temporary
filename, and a compilation cache that served later compiles from cache so the
intended hook never ran.

\paragraph{Earlier captured-output controls.}
Two smaller controls preceded this batch and are retained as supporting
evidence. In an MLIR test, adding an offset to a generated index changes
CIVIC's verdict from \texttt{VALID} to \texttt{INVALID}. A separate change
narrows an index to an integer type that may not preserve its value, causing
the frontend to report \texttt{NO-CONTRACT} because it cannot represent the
modified arithmetic faithfully.

\paragraph{Finite-width arithmetic in the XLA frontend.}
The XLA frontend declines a region when it cannot establish that every
arithmetic intermediate remains within the signed 32-bit range. This check
covers both address expressions and expressions used in branch conditions,
because overflow in a condition can change which piece of the mapping
executes. The frontend admits conditions in stages, using bounds already
established before each condition, so a condition cannot justify the
arithmetic used to compute itself.

The regression tests cover a sum whose runtime start ranges over all signed
32-bit values, which the frontend declines, and a restricted range for which
the same sum remains representable and is checked. They also verify that a
condition cannot justify its own arithmetic and that an empty region requires
no arithmetic evaluation. Table~\ref{tab:s32-controls} names the two controls; they pass at revision
\texttt{5b51578180}.

\begin{table}[ht]
\centering
\small
\setlength{\tabcolsep}{3pt}
\begin{tabular}{@{}>{\raggedright\arraybackslash}p{3.1cm}>{\raggedright\arraybackslash}p{4.4cm}@{}}
\toprule
Control & Test \\
\midrule
Declines what can wrap; checks what cannot & \texttt{test\_s32\_arithmetic\_} \texttt{gate\_declines\_only\_} \texttt{what\_can\_wrap} \\[3pt]
No self-justifying condition & \texttt{test\_s32\_gate\_does\_} \texttt{not\_justify\_arithmetic\_} \texttt{with\_its\_own\_condition} \\
\bottomrule
\end{tabular}
\caption{Regression controls for finite-width arithmetic, in
\texttt{frontends/xla/test/test\_xla\_witness.py}.}
\label{tab:s32-controls}
\end{table}

\paragraph{Frontend failures found during development.}
Three development failures led to repairs or restrictions, and we report them
separately from the fresh-configuration results. First, the XLA frontend
encoded 32-bit arithmetic as unbounded; the finite-width restriction above
replaces that encoding. Second, the original \texttt{audit-loop-coalescing}
frontend failed to recover the generated loop and reused the source action
count, producing an empty execution domain and a false \texttt{VALID}. Its
revised construction declines the affected cases, including some genuinely
empty transformations, so the change prevents the false \texttt{VALID} without
restoring detection in that configuration (Appendix~\ref{app:comparisons}
gives the consequence for the execution comparison). Third, an XLA witness
admitted values inconsistent with a runtime variable's definition, producing
an unreachable counterexample; constraining the variable to its clamped
definition removed that report.

\paragraph{IREE historical-bug replays.}
Section~\ref{sec:encoder-validation} reports seven IREE experiments that remove a
known fix and rerun the same audited input: six change from \texttt{VALID} to
\texttt{INVALID} and one yields \texttt{NO-CONTRACT}. The independent control
for each is listed below. Each control is an observation on the audited input,
made without the witness or the checker. Five recipes audit programs, and for
those we re-run the audited production pass on that input at both builds and
compare the generated IR.

\begin{itemize}
  \item \textbf{iree-23142}: at the pin the pass rebuilds the pre-encoding
    coordinates before comparing them; the revert compares
    \texttt{linalg.index 0} against \texttt{linalg.index 1} in tiled
    coordinates.
  \item \textbf{iree-24266}: the revert folds the \texttt{insert\_slice} into
    the store, dropping the load of the destination and writing only rows
    1--2 of a \(4\times1\) result.
  \item \textbf{iree-24349}: after the unit dimension is dropped the pin emits
    \texttt{index 1} and \texttt{index 2}; the revert leaves \texttt{index 2}
    and \texttt{index 3}.
  \item \textbf{iree-gather}: the \texttt{uge} subview-bound guard before
    \texttt{amdgpu.gather\_to\_lds} is present at the pin and absent at the
    revert.
  \item \textbf{iree-inner-tiled}: the revert's own verifier rejects the
    audited input with \texttt{inner\_tiled op shape does not match iteration
    bounds}.
  \item \textbf{iree-data-tile-24437}: this lane audits a layout attribute
    rather than a program, so there is no pass output to compare. Asking each
    build what undistributed tile type that same attribute requires gives
    \texttt{vector<2x16x1xf32>} at the pin and \texttt{vector<32x1xf32>} at
    the revert, differing by exactly the swizzle permutation the fix restores.
  \item \textbf{iree-24217}: the revert does not transform the trigger at all,
    so the production pass no longer emits the form the frontend recognizes and
    witness construction fails. The \texttt{NO-CONTRACT} is the correct
    outcome and is not evidence about the defect either way.
\end{itemize}

Two limits apply throughout. The observations are of generated IR or required
types, not of execution. And detection here is of a defect reintroduced by
reverting a known fix, with frontends written knowing it, so these experiments
do not measure prospective discovery.
\section{Obligation and Execution Comparisons}
\label{app:comparisons}

\paragraph{Checking modes compared.}
Table~\ref{tab:obligations} runs one captured instance under different
selected obligations, for the 135-of-150 coverage case of
Section~\ref{sec:eval-bugs} and for two MLIR bugs.

\begin{table*}[ht]
\centering\small\setlength{\tabcolsep}{4pt}
\begin{tabular}{@{}>{\raggedright\arraybackslash}p{3.3cm}>{\raggedright\arraybackslash}p{3.0cm}ll>{\raggedright\arraybackslash}p{4.4cm}@{}}
\toprule
Case & Mode & Verdict & Violated obligation & Restricted mode and verdict \\
\midrule
In-bounds wrong address (MLIR split reduction) & \texttt{address} & \texttt{INVALID} & address correspondence & \texttt{in\_bounds}: \texttt{VALID} \\
Out-of-bounds access (MLIR affine super-vectorization) & \texttt{physical\_bounds} & \texttt{INVALID} & physical bounds & \texttt{address}: \texttt{VALID} \\
135-of-150 omission (TorchInductor loop splitting) & \texttt{full} & \texttt{INVALID} & coverage & \texttt{in\_bounds}, \texttt{address}, \texttt{physical\_bounds}: each \texttt{VALID} \\
\bottomrule
\end{tabular}
\caption{Within each row, the same captured instance is checked under the
listed modes; unlisted modes were not evaluated. For the out-of-bounds case
the claimed address equals the expected address by construction, so its
\texttt{VALID} address result does not demonstrate independent address
agreement. The in-bounds wrong-address case uses an independently recovered
expression.}
\label{tab:obligations}
\end{table*}

\paragraph{Obligation-selection control.}
The artifact also retains a valid reduction as a scope control, not listed in
Table~\ref{tab:obligations}. Write uniqueness does not apply to an
accumulation, so the frontend does not select it there; the control records an
obligation that is inapplicable, which differs from one that is selected and
holds.

\paragraph{Execution comparison.}
Three confirmed bugs have execution drivers, exercising vector-to-SCF lowering
with a negative start, SCF front peeling on a dynamic zero-trip loop, and
OpenACC lowering with a negative step. On all three, directed execution and
CIVIC both expose the defect. Random execution also detects the two cases that
have random drivers; the OpenACC case has none. Input policies were fixed
beforehand, without consulting witnesses or counterexamples. The vector-to-SCF
signal arises from an out-of-bounds read and is reported as a memory-safety
outcome for every arm. The comparison establishes no detection-yield advantage
for CIVIC on these cases, and the provisional timings support no performance
conclusion.

The execution comparison evaluates a selected audit configuration for each
bug, whose outcome can differ from that of another CIVIC configuration. For
loop coalescing, the selected \texttt{audit-loop-coalescing} configuration is
the one whose original construction produced a false \texttt{VALID} and whose
revised construction declines the affected cases
(Appendix~\ref{app:validation}). A
separate configuration, \texttt{audit-signed-trip-products}, detects the
compiler bug through logical-bounds violations in witnesses representing the
coalesced actions.

For \texttt{WhileMoveIfDown}, the comparison's selected address check does not
cover the faulty value forwarding, whereas
\texttt{audit-scf-value-reconstruction} derives the expected exit state from
the source recurrence and compares it with the generated exit state through a
one-point address claim. The two quantities it compares, 20 and 2, are
encoded exit states rather than addresses recovered from a generated memory
access. That configuration returns \texttt{INVALID}, with independent
execution subsequently confirming the defect. We retain the original
configuration-specific outcomes in the comparison while counting each compiler
bug once in the detection results. A sixth selected case, \texttt{async-parallel-for},
could not be run: lowering its \texttt{async.execute} form through the
async-to-LLVM pipeline fails inside LLVM code generation, and we did not
establish the cause. It therefore contributes no execution comparison.

\section{Comparison with MLIR-TV}
\label{app:mlirtv}

We examine the applicability of CIVIC and MLIR-TV using five test cases from
CIVIC's existing findings and additional tests from MLIR-TV's own suite. The
five cases belong to one upstream issue, llvm-project \#220505, in which
transformations change a structured operation's iteration domain without
remapping \texttt{linalg.index}. MLIR-TV checks refinement between supplied
source and output programs, whereas CIVIC runs a production transformation and
checks selected indexing obligations through witnesses constructed from that
execution. The experiments therefore examine which inputs each integration
supports and whether it reaches a verdict on faulty outputs and correct
controls. Because we selected the bug cases from CIVIC's existing findings,
these results do not establish the tools' relative bug-detection rates.

\paragraph{Baseline setup and health.}
We use MLIR-TV HEAD \texttt{897c870}, whose source is identical to
\texttt{2e53307} of 13 November 2024, built in its own CI image
\texttt{strikef/mlir-tv-ci-base:2024-11-22} (LLVM \texttt{9894cd5febbb},
Z3 4.8.13, cvc5 1.2.0). An earlier attempt to build it against LLVM
revisions outside this image failed, so the pinned image is used throughout. At this pin MLIR-TV
passes its Opts suite (12/12) and all its Litmus suites except one
expected-invalid memref case, \texttt{copy-fill-bad}, which times out at both
30~s and 600~s with Z3 and with cvc5; its correct counterpart validates in
121~ms. MLIR-TV runs isolated under bubblewrap, takes each pair as source and
output files, and is stopped externally at 30~s. Its own exit codes are
recorded: unsupported input, target parse failure, solver timeout, and the
external limit are distinct outcomes. MLIR-TV encodes no \texttt{scf} or
\texttt{vector} operations, so the shared ground is loop-free
\texttt{linalg}, \texttt{tensor}, and \texttt{memref} transformations.

\paragraph{Pairs and ground truth.}
For each of five bug tests we form a faulty pair and a control pair. The
faulty source is the retained bug test, byte-identical. The control keeps the
same \texttt{linalg.generic} and audit configuration but places the anchored
\texttt{linalg.index} on a dimension whose loop position the rewrite
preserves, so it is a correct instance of the same pass, not a fixed version
of the faulty input; no fixed build is available. Outputs come from running the
upstream rewrite at the witness-opt pin (LLVM \texttt{57b5017e0102}) through
its transform op (\texttt{structured.split\_reduction},
\texttt{structured.decompose}, or \texttt{structured.pack}), with parameters
equal to the source's own audit configuration; nothing is hand-written. CIVIC
runs \texttt{-audit-linalg-partial-reduction} or
\texttt{-audit-linalg-index-rewrites} followed by \texttt{-verify-index-witness}
on the source; the audit clone-runs the same upstream function. Expected
behaviour is established by execution: source and output are lowered for the
CPU at the pin and run with \texttt{mlir-runner} on eight seeded random inputs.
Every faulty output differs from its source on 8 of 8 inputs, and every
control output matches its source on 8 of 8.

\begin{table*}[t]
\centering
\small
\setlength{\tabcolsep}{4pt}
\begin{tabular}{@{}>{\raggedright\arraybackslash}p{3.6cm}>{\raggedright\arraybackslash}p{2.0cm}>{\raggedright\arraybackslash}p{2.4cm}>{\raggedright\arraybackslash}p{2.0cm}>{\raggedright\arraybackslash}p{5.4cm}@{}}
\toprule
Bug test & CIVIC: faulty / control & MLIR-TV: faulty / control & Selected CIVIC obligation & Baseline restriction \\
\midrule
Split reduction, extent 4 \newline {\scriptsize\texttt{linalg-split-} \texttt{reduction-index-remap}} & \texttt{INVALID} / \texttt{VALID} & timeout / timeout & address corresp. & No verdict within 30~s on either pair \\[3pt]
Split reduction, extent 8 \newline {\scriptsize\texttt{\ldots-nondegenerate}} & \texttt{INVALID} / \texttt{VALID} & timeout / timeout & address corresp. & As above \\[3pt]
Convolution decomposition \newline {\scriptsize\texttt{linalg-decompose-} \texttt{convolution-index-remap}} & \texttt{INVALID} / \texttt{VALID} & unsupported / unsupported & address corresp. & Source rejected: a convolution-shaped \texttt{linalg.generic} is outside its encoded forms \\[3pt]
Convolution decomposition, dropped dimension \newline {\scriptsize\texttt{\ldots-dropped-index-remap}} & \texttt{INVALID} / \texttt{VALID} & unsupported / unsupported & address corresp. & As above \\[3pt]
Pack index remap \newline {\scriptsize\texttt{linalg-pack-index-remap}} & \texttt{INVALID} / \texttt{VALID} & target unparsable / target unparsable & address corresp. & Output contains \texttt{linalg.pack}/\texttt{linalg.unpack}, absent at the baseline's LLVM; renaming them to \texttt{tensor.pack}/\texttt{tensor.unpack} (diagnostic only) still gives ``Unknown op'' \\
\bottomrule
\end{tabular}
\caption{CIVIC and pinned MLIR-TV on five MLIR bug tests, each with its faulty
production output and a correct control instance of the same pass, under a
30~s limit per validation. Execution confirms that every faulty output differs
from its source and every control matches. The five tests are rewrite sites
of one open upstream issue, llvm-project \#220505, not five upstream issues.
Timeouts, unsupported inputs, and parse failures are distinct outcomes and are
not verdicts.}
\label{tab:mlirtv}
\end{table*}

\paragraph{Results.}
CIVIC's verdicts agree with the execution checks on all ten source/output
pairs, returning \texttt{INVALID} for the five faulty cases and \texttt{VALID}
for their controls (Table~\ref{tab:mlirtv}). MLIR-TV reaches no conclusive
verdict on these pairs within the 30~s budget, with four runs timing out, four
rejecting unsupported inputs, and two unable to parse the generated target. The
timeouts occur on both split-reduction cases and their correct controls, and
persist in separate diagnostic runs that raise the per-query SMT limit to
600~s.

\paragraph{Convolution-to-im2col across compiler versions.}
MLIR-TV's \texttt{tests/opts/\allowbreak conv2d-to-img2col/\allowbreak nhwc\_filter} test transforms a
two-dimensional convolution into im2col followed by matrix multiplication,
using a \(1\times16\times16\times4\) input and a \(3\times3\times4\times16\)
filter with \texttt{f32} elements. Both tools accept the source unchanged, but
they check outputs from different compiler versions. MLIR-TV validates its
stored target, produced by IREE's 2022
\texttt{-iree-flow-convert-conv2d-to-img2col} pass, in \(5.6\)~s. CIVIC's
\texttt{-audit-linalg-convolution} audit with \texttt{mode=im2col} runs the
current \texttt{linalg::rewriteInIm2Col} implementation at the evaluated LLVM
revision and returns \texttt{VALID} for two witnesses covering logical bounds on
the packed input and address correspondence of the im2col gather.

The current rewrite expresses the gather through a single indexing map
containing floor division and remainder, which MLIR-TV rejects with
``unsupported affine Expr.'' CIVIC, in turn, constructs witnesses from the
rewrite it runs and cannot check MLIR-TV's stored target as an external input.
Executing the source and both targets on eight seeded inputs produces identical
results, but the integration restrictions prevent us from obtaining conclusive
verdicts from both tools on the same source/output pair.

MLIR-TV's \texttt{fold-memref-subview-op} tests (\texttt{const\_tensor},
\texttt{var\_tensor}, \texttt{rank\_reduction}) cover the memref alias fold
that CIVIC audits with \texttt{-audit-memref-fold}. CIVIC declines all three as
\texttt{NO-CONTRACT}, because its audit supports only static subviews and these
have dynamic offsets, sizes, or strides.

\section{Auditing Without GPU Access}
\label{app:no-gpu}

Section~\ref{sec:discussion} reports an XeGPU audit and two XLA nested-slice
audits run without GPU device access. Each audit starts from retained source
or compiler artifacts and performs witness construction and checking; none
replays a serialized witness. This experiment supersedes an earlier single
XeGPU run on a host where device nodes remained visible.

\paragraph{Sandbox.}
The audits run under bubblewrap with the host root mounted read-only and a
fresh minimal \texttt{/dev} containing no \texttt{/dev/nvidia*} and no
\texttt{/dev/dri}. \texttt{/proc} and \texttt{/tmp} are private and every
namespace is unshared, so there is no network; \texttt{CUDA\_VISIBLE\_DEVICES}
is empty and \texttt{JAX\_PLATFORMS=cpu}. Inside the sandbox, opening
\texttt{/dev/nvidia0} fails and \texttt{nvidia-smi} sees no GPU. The host has an
NVIDIA GPU, so device independence is shown by the sandbox and the trace
rather than by the absence of hardware.

\begin{table*}[t]
\centering
\small
\setlength{\tabcolsep}{4pt}
\begin{tabular}{@{}>{\raggedright\arraybackslash}p{2.0cm}>{\raggedright\arraybackslash}p{3.4cm}>{\raggedright\arraybackslash}p{2.7cm}>{\raggedright\arraybackslash}p{2.1cm}>{\raggedright\arraybackslash}p{3.0cm}>{\raggedright\arraybackslash}p{1.1cm}r@{}}
\toprule
Audit & Input artifacts (\texttt{sha256} prefix) & Audited target & Selected obligation & Recorded verdict & Repro. & Wall \\
\midrule
B1 XeGPU & {\scriptsize\texttt{xegpu-packed-lane-} \texttt{reduction-} \texttt{provenance.mlir}} (\texttt{8369cb81}) & XeGPU subgroup-to-lane value distribution, run on a clone & address corresp.\ (16 witnesses); logical bounds (16) & 16 \texttt{INVALID} [address corresp.] at points (0) and (1), claimed 1 vs.\ layout 0 and 0 vs.\ 1; 16 \texttt{VALID} & identical & 0.06~s \\[3pt]
B2 XLA nested dynamic slice & {\scriptsize\texttt{xa/repro/} \texttt{before\_algsimp.txt}} (\texttt{a329df09}), {\scriptsize\texttt{after\_algsimp.txt}} (\texttt{430f5ce8}) & AlgebraicSimplifier nested dynamic-slice fold & address corresp. & \texttt{INVALID} at \((3,5,12)\): claimed 17 vs.\ layout 13 & identical & 0.47~s \\[3pt]
B3 XLA nested dynamic slice, start in range & {\scriptsize\texttt{xa/inrange/} \texttt{before\_algsimp.txt}} (\texttt{8afee87b}), {\scriptsize\texttt{after\_algsimp.txt}} (\texttt{17f19a59}) & Same fold; the program clamps the start into range & address corresp. & \texttt{VALID} at the caller input & \texttt{VALID} & 0.47~s \\
\bottomrule
\end{tabular}
\caption{Audits reproduced in a sandbox without GPU device nodes. Verdicts for
B2 and B3 are at the caller input; symbolic-region results are reported
separately in the text. Wall times are single observed durations and support
no performance claim.}
\label{tab:no-gpu}
\end{table*}

\paragraph{Audits.}
Table~\ref{tab:no-gpu} reports three audits that reproduce their recorded
verdicts. The XeGPU audit (B1) runs \texttt{witness-opt} with
\texttt{-audit-xegpu-sg-to-lane-values} and \texttt{-verify-index-witness},
while the XLA audits (B2 and B3) construct witnesses from HLO captured before
and after the algebraic simplifier. At the recorded caller inputs, B2 returns
\texttt{INVALID} and B3 returns \texttt{VALID}; their symbolic-region results
cover different parameter domains and are reported separately, following
Section~\ref{sec:index-witness}. B2's symbolic analysis checks 210 of 256 clamp
regions, yielding 200 \texttt{VALID} and 10 \texttt{INVALID} results, and
declines the remaining 46 because their 32-bit arithmetic can wrap.

B3 also produces an \texttt{INVALID} symbolic-region witness at
\((3,-2^{31},15)\), a sample admitted by the encoded leaf ranges but excluded by
the program. The retained HLO constrains the outer start to
\(\min(5,\max(0,\mathit{start}))\in[0,5]\) and the inner start to
\(\operatorname{clamp}(0,\cdot,14)\in[0,14]\), so neither sampled start is
reachable. The earlier domain repair described in
Appendix~\ref{app:validation} constrained a different variable; these
symbolic-region checks still use full signed 32-bit leaf ranges and flag
counterexamples for validation against their producers. B2 exhibits the same
limitation, and we exclude these unreachable counterexamples from the
compiler-bug count.

\paragraph{Trace attribution.}
The whole run was traced with \texttt{strace -f} for \texttt{execve},
\texttt{open}, \texttt{openat}, and \texttt{openat2}, and every open was
attributed to the program that issued it. The checked names were
\texttt{/dev/nvidia*}, \texttt{/dev/dri}, \texttt{libcuda},
\texttt{libnvidia*}, \texttt{libcudart}, \texttt{libze\_loader},
\texttt{libOpenCL}, and \texttt{iris\_dri}. The audit processes,
\texttt{witness-opt} and the Python interpreter running the XLA frontend,
opened no GPU-named files. The only GPU-named opens in the trace come from the
sandbox probes (the \texttt{/dev/nvidia0} open test and \texttt{nvidia-smi},
whose device opens fail with \texttt{ENOENT}) and from the JAX recheck below,
whose CUDA plugin opens the \texttt{libcuda} and \texttt{libcudart} library
files but no device node, and runs on the CPU.

\paragraph{Independent rechecks.}
Every emitted witness was decided again by Z3 through the harness of
Appendix~\ref{app:backends}, and each counterexample was replayed by that
harness's concrete evaluator, which uses the checker's arithmetic but none of
its decision code. All 16 B1 address-correspondence counterexamples recheck and
all 16 B1 logical-bounds witnesses are \texttt{VALID}; B2's reported witness and
its region witness both recheck; B3's caller-input witness is \texttt{VALID},
and its region-witness counterexample is a genuine violation of that witness
but unreachable in the program, as above. For B2, the retained differential
recipe \texttt{xla\_nested\_dynamic\_slice\_roll.py}, run on the CPU inside the
sandbox with jaxlib 0.11.2, gives \([50,60,70,80]\) under \texttt{jit}, whereas
op-by-op execution and NumPy give the expected \([10,20,30,40]\), confirming
the defect by execution. B1 has no execution recheck, because its target is
Intel XeVM and no such device or runtime is involved.

The XeGPU compiler defect is confirmed separately from this audit, by its
upstream fix: the audited compiler is at pin \texttt{57b5017e0102}, and the fix
is \texttt{04659071744a} (llvm-project \#223077).

\paragraph{Host dependencies.}
\texttt{witness-opt} (\texttt{sha256} prefix \texttt{533a195c}, LLVM
\texttt{57b5017e0102}) links only \texttt{libz}, \texttt{libstdc++},
\texttt{libm}, \texttt{libgcc\_s}, and \texttt{libc}. B2 and B3 need only the
Python 3.12.3 standard library together with the XLA frontend scripts and the
shared witness package; they read the retained HLO dumps and need no JAX, XLA,
or CUDA. The recheck tools are not needed by the audits.

\section{Applicability Corpora and Outcomes}
\label{app:applicability}

Table~\ref{tab:applicability-counts} gives the counts behind Figure~\ref{fig:applicability}, and
Table~\ref{tab:integration-cost-counts} those behind Figure~\ref{fig:integration-cost}. The qualifications stated in those
captions apply unchanged.
\begin{table*}[ht]
\centering
\small
\setlength{\tabcolsep}{4pt}
\begin{tabular}{@{}llrrrrrr@{}}
\toprule
Frontend & Evaluation unit & Total & Resolved & \texttt{NO-CONTRACT} & \texttt{UNK.} & Pass fail. & Unres. \\
\midrule
MLIR & Transformation stages & 158 & 116 & 34 & 0 & 8 & 0 \\
XLA & Fusion output instructions & 1,000 & 879 & 120 & 0 & 0 & 1\textsuperscript{\dag} \\
IREE & Audit invocations & 6,699 & 3,821 & 2,870 & 0 & 8 & 0 \\
TorchInductor & Instrumentation rec. & 1,951,123 & 1,493,342 & 457,781 & 0 & 0 & 0 \\
\bottomrule
\end{tabular}
\caption{Applicability counts behind Figure~\ref{fig:applicability}. Resolved
counts \texttt{VALID} and \texttt{INVALID} outcomes. \texttt{UNK.} counts
only checker-issued outcomes, where the checker received a witness and could
not decide an obligation exactly; there are none. Recorded separately:
production-pass failures, which prevent checking the intended transformation
output, and the one XLA case that is unresolved at harness level, matching
neither a definite timeout nor a known checker path. Eight seeded
TorchInductor compilation failures use a different counting unit and are not
included here.}
\label{tab:applicability-counts}
\end{table*}
\paragraph{IREE audit invocations.}
The 1,317 dispatch sources give 4,247 lane/source pairs, since one source can
be applicable to more than one audit lane. Each pair contributes a baseline
invocation, which places no restriction on where within the source the audit
applies. Five lanes additionally invoke the audit once per occurrence of a
lane-specific token in the input text, and one lane once per candidate found
by matching a layout-producing operation to its consumer; together these give
6,699 invocations. A textual occurrence count can exceed the number of
matching operations, so some invocations have no operation to audit and
record \texttt{NO-CONTRACT}.

\paragraph{TorchInductor corpus composition.}
The 22,161 compilation cases comprise a pinned release, 19 nightly
configurations, and 12,000 seeded programs. Only the seeded campaign retains
records at the granularity Table~\ref{tab:inductor-populations} reports, so
that decomposition covers its 1,205,377 records rather than all 1,951,123.

\paragraph{What these rates do not measure.}
The applicability rates report construction and checking outcomes for the
recorded audit opportunities. They do not measure whether a frontend selected
every obligation relevant to the transformation it audits.

TorchInductor's \texttt{records[]} keeps up to three entries per
(lane, hook, verdict) per case, so sampled reason counts are not proportional
to the population. We classify recorded reasons as unsupported semantics, extraction failures, or
correspondence failures. Exact totals exist per (lane, hook), so we
attribute a hook's whole total to a category when every reason sampled from it
agrees. This is an inference from the sample to the hook, not an exhaustive
classification of every record: an unsampled record in an attributed hook could
belong to another category. On that basis 255,568 of the 313,486 seeded
\texttt{NO-CONTRACT} records are attributed, leaving 57,918 in six hooks whose
sampled reasons span categories. The most frequent recorded
limitations are an index variable with no static range, a symbolic shape, a
non-constant divisor, and a layout the frontend cannot read from the IR node.

\paragraph{Denominator sensitivity.}
Two categories may contribute records without an additional indexing check:
hooks with no indexing structure to audit, and hooks whose check is already
represented by another witness. Their exact hook totals bound these
contributions by 22,094 and 10,906 records, respectively. Removing the maximum
contribution from both categories would raise the seeded campaign's resolved
fraction from 74.0\% to 76.1\%. This calculation measures sensitivity to the
counting convention; neither percentage estimates the probability of
constructing a witness conditional on a transformation occurring.

\paragraph{Other frontends.}
MLIR's 34 outcomes resolve to eight encoding limitations and 26 carrying
\texttt{hunt.py}'s fallback label, which is returned for any reason its
specific patterns miss and so cannot separate an absent operation from one in
an unsupported form. IREE's \texttt{gate2-corpus.json} stores truncated
diagnostics. The detailed analysis of \texttt{NO-CONTRACT} reasons covers the
19 cases for which a full fail-closed reason was retained,
and the XLA summaries record counts rather than per-root reasons.
\section{Measurement Protocols and Detailed Results}
\label{app:setup}

Table~\ref{tab:setup-full} gives the per-frontend setup behind the integration
costs.
\begin{table*}[t]
\centering
\small
\begin{tabular}{@{}lllll@{}}
\toprule
Frontend & Audited revision & Trials & Percentile & Components separated \\
\midrule
MLIR & LLVM \texttt{57b5017e0102}\textsuperscript{\dag} & 20 pairs/config & Nearest sample & None; whole-tool time \\
IREE & IREE \texttt{5fbfea5ac9}\textsuperscript{\dag} & 20 pairs/config & Nearest sample & None; whole-tool time \\
TorchInductor & PyTorch 2.14.0+cu130; Python 3.12.14 & 15 pairs/program & Linear interp. & Capture; deferred check \\
XLA & XLA \texttt{645c721deeb0} & 15 trials/fixture & Linear interp. & Construction; checking \\
\bottomrule
\end{tabular}
\caption{Integration-cost setup. \emph{Trials} is the retained measurement
count and \emph{Percentile} the within-configuration convention; aggregation
across configurations is stated in the text. \textsuperscript{\dag}Not an
upstream hash; see the paragraph on audited revisions.}
\label{tab:setup-full}
\end{table*}
\paragraph{Measurement setup.}
All integration-cost experiments use the same host: an AMD Ryzen 7 7800X3D (8 cores, 16
threads) running Linux 6.17.0-35-generic, x86\_64, glibc 2.39. The NVIDIA RTX
PRO 4000 Blackwell SFF Edition GPU is exercised only by the TorchInductor
experiment; the other three are CPU-only compiler work. Each experiment ran
and discarded one warm-up pair beforehand, or one warm-up trial for XLA.
Paired experiments interleave the two arms within each pair. The native runs
disable compiler threading, run one job at a time, and discard output;
TorchInductor uses a fresh compilation cache per trial.

\paragraph{Audited revisions are not all upstream.}
Two of the four builds carry one commit from this work on top of a named
upstream base, so neither hash resolves in the upstream repository. The MLIR
build uses LLVM \texttt{57b5017e0102}, which is upstream
\texttt{31a1c03fe67c} plus one SCF commit clamping normalized loop sizes where
they are combined. The IREE build uses \texttt{5fbfea5ac9}, which is upstream
\texttt{a5ca3e2bea} plus one LLVMGPU commit sizing the \texttt{mma.sync} LHS
fragment by element width. The XLA revision \texttt{645c721deeb0} is upstream.

\paragraph{Aggregation.}
Within each configuration, the native harnesses compute quantile \(f\) by
sorting the \(n\) retained samples and selecting the observed value at
zero-based index \(\operatorname{round}((n-1)f)\), while TorchInductor and XLA
use linear interpolation. For the MLIR and IREE summary ratios, we pool the
audit-to-pass ratios from 20 paired trials in each of eight configurations,
giving 160 ratios per frontend. We then apply the same sample-selection rule at
\(f=0.5\), so the reported median is an observed paired ratio from the pooled
trials rather than a median of configuration-level medians.

\paragraph{Excluded configuration.}
A configuration contributes a ratio only when no trial of its reference run
reports a pass failure or a timeout. The IREE
\texttt{reconcile-translation-info} configuration fails this test. The pass
creates a workgroup-identifier operation from IREE's HAL dialect without
declaring that dialect among its dependencies, so running it in isolation, as
a timing reference does, aborts inside the pass while creating the operation.
The audit does not encounter this because its own pass declares the dialect,
as would any pipeline that loads it beforehand. The recorded \(1.08\)~s
reference duration is therefore dominated by crash handling rather than pass
work.

\paragraph{Per-configuration dispersion.}
Table~\ref{tab:dispersion} gives both arms for every native configuration with its spread over the retained trials, so a ratio can be read against what it is a ratio of and against how much the trials varied.
\begin{table*}[t]
\centering\small\setlength{\tabcolsep}{4pt}
\begin{tabular}{@{}llrrrrr@{}}
\toprule
Frontend & Configuration & \multicolumn{2}{c}{Reference (ms)} & \multicolumn{2}{c}{Audit (ms)} & \shortstack{Median paired\\ratio} \\
\cmidrule(lr){3-4}\cmidrule(lr){5-6}
 & & median & $p95$ & median & $p95$ & median \\
\midrule
MLIR & \texttt{sparse-reinterpret-map} & 8.75 & 9.11 & 8.93 & 9.95 & 1.043$\times$ \\
MLIR & \texttt{async-parallel-for} & 9.37 & 10.01 & 9.82 & 10.23 & 1.043$\times$ \\
MLIR & \texttt{xegpu-wg-to-sg-distribute} & 8.47 & 8.89 & 9.11 & 9.50 & 1.087$\times$ \\
MLIR & \texttt{xegpu-sg-to-lane-distribute} & 8.41 & 8.99 & 9.40 & 9.84 & 1.115$\times$ \\
MLIR & \texttt{xegpu-blocking} & 8.54 & 9.39 & 10.03 & 10.47 & 1.188$\times$ \\
MLIR & \texttt{scf-for-loop-peeling} & 8.74 & 14.74 & 10.58 & 20.91 & 1.236$\times$ \\
MLIR & \texttt{affine-loop-fusion} & 12.32 & 12.62 & 15.53 & 16.11 & 1.262$\times$ \\
MLIR & \texttt{xegpu-propagate-layout} & 11.17 & 11.64 & 15.72 & 16.62 & 1.410$\times$ \\
\midrule
IREE & \texttt{lane9-decompose-im2col} & 11.86 & 12.34 & 12.37 & 13.08 & 1.036$\times$ \\
IREE & \texttt{lane7-fold-affinemin} & 10.29 & 10.94 & 10.49 & 10.91 & 1.040$\times$ \\
IREE & \texttt{lane6-gpu-distribute-forall} & 10.75 & 11.31 & 11.18 & 11.94 & 1.041$\times$ \\
IREE & \texttt{lane1-gpu-pack-partial-reductions} & 11.40 & 12.02 & 11.87 & 12.50 & 1.046$\times$ \\
IREE & \texttt{lane8-collapse-dimensions} & 10.77 & 11.22 & 11.18 & 11.92 & 1.049$\times$ \\
IREE & \texttt{lane10-decompose-winograd} & 11.57 & 11.80 & 12.17 & 12.58 & 1.058$\times$ \\
IREE & \texttt{lane2-materialize-encoding-index} & 14.72 & 15.44 & 17.41 & 17.71 & 1.187$\times$ \\
IREE & \texttt{lane3-vector-distribute} & 11.18 & 11.87 & 44.60 & 45.20 & 3.982$\times$ \\
\bottomrule
\end{tabular}
\caption{Both arms per native configuration, over the 20 retained paired trials each. The ratio column is the configuration's median paired ratio; the manuscript's headline pools all 160 raw per-trial ratios instead of taking a median of these medians. \texttt{reconcile-translation-info} is excluded by the successful-reference criterion and appears in neither column.}
\label{tab:dispersion}
\end{table*}
\paragraph{TorchInductor and XLA dispersion.}
Tables~\ref{tab:disp-inductor} and~\ref{tab:disp-xla} give the retained
spread behind the point estimates.

\begin{table}[ht]
\centering\small\setlength{\tabcolsep}{2.5pt}
\begin{tabular}{@{}>{\raggedright\arraybackslash}p{1.9cm}rrrr@{}}
\toprule
& \multicolumn{2}{c}{Capture}  & \multicolumn{2}{c}{Deferred} \\
\cmidrule(lr){2-3}\cmidrule(lr){4-5}
Program & median & $p95$ & median & $p95$ \\
\midrule
Storage bounds & 17.8 & 27.2 & 11.36 & 11.86 \\
Loop splitting & 5,512.8 & 5,658.2 & 103.39 & 104.94 \\
Reduction & 44.0 & 50.1 & 44.84 & 45.41 \\
\bottomrule
\end{tabular}
\caption{TorchInductor dispersion in milliseconds over 15 retained pairs, for
the programs \texttt{i3-storage}, \texttt{i5-loop-split}, and
\texttt{i6-reduction} in row order.}
\label{tab:disp-inductor}
\end{table}

\begin{table}[ht]
\centering\small\setlength{\tabcolsep}{4pt}
\begin{tabular}{@{}>{\raggedright\arraybackslash}p{4.4cm}rr@{}}
\toprule
Fixture & median & $p95$ \\
\midrule
Nested dynamic slice \newline {\scriptsize\texttt{xa-nested-dynamic-slice-repro}} & 68.34 & 71.84 \\
GPU slice-copy offsets \newline {\scriptsize\texttt{xb-gpu-dus-copy-repro}} & 8.42 & 9.88 \\
Fused update-and-roll \newline {\scriptsize\texttt{xc-dus-dynamic-roll-fusion}} & 23.70 & 24.95 \\
Loop-carried start \newline {\scriptsize\texttt{xd-loop-carried-start}} & 8.00 & 8.72 \\
SPMD shard offsets \newline {\scriptsize\texttt{xd-spmd-shard-offsets}} & 7.79 & 8.48 \\
\bottomrule
\end{tabular}
\caption{XLA total processing in milliseconds over 15 retained trials, with
each fixture's artifact identifier beneath its name.}
\label{tab:disp-xla}
\end{table}

\paragraph{XLA construction and checking.}
XLA is the one frontend whose measurements separate the two components.
Construction takes under \(1\)~ms for the two-witness XB and XD fixtures,
\(7.30\)~ms for XC's 128 witnesses, and \(9.68\)~ms for XA's 512 witnesses.
Checker invocation costs \(2.2\times\) construction for XC and
\(6\)--\(60\times\) for the other fixtures. The five fixtures audit nested
dynamic slices, the GPU dynamic-slice-copy offset path, a fused update-and-roll
indexing map, and runtime start expressions.

\paragraph{Obligation latency.}
The per-obligation timings in the main text come from
\texttt{timeObligation} in the checker, which wraps a single obligation's
decision function in \texttt{std::chrono::steady\_clock} and emits the elapsed
microseconds as a remark. It excludes witness construction, parsing, and
process startup. The harness records durations in integer microseconds. Address
correspondence has a recorded median of \(1\)~\(\mu\)s, which is close to the
measurement granularity and should not be interpreted as a precise
sub-microsecond timing estimate.

Across the MLIR census, the 95th-percentile latencies are
\(2~\mu\mathrm{s}\) for address correspondence over 50 samples,
\(75~\mu\mathrm{s}\) for physical bounds over 98 samples, and
\(253~\mu\mathrm{s}\) for logical bounds over 381 samples. Write uniqueness and
coverage each have 98 samples, with 95th-percentile latencies of \(16.5\) and
\(182.7\)~ms, respectively; coverage has a median of \(3.0\)~ms. Mask
completeness has only three samples, whose 95th percentile is
\(88~\mu\mathrm{s}\), so we omit it from the main text because this sample is
insufficient to characterize its latency distribution.
Appendix~\ref{app:backends} reports a separate backend comparison using a
different measurement harness on 696 replayed census queries and 217 queries
from retained cases, giving its reported percentiles a different population
from the measurements here.
\begin{table}[ht]
\centering
\small
\setlength{\tabcolsep}{3pt}
\begin{tabular}{@{}lrrrr@{}}
\toprule
Program & \shortstack{Baseline time\\to first result} & \shortstack{Capture\\increase} & \% & \shortstack{Deferred\\check} \\
\midrule
\texttt{i3-storage} & 974.6 & 17.8 & 1.8\% & 11.4 \\
\texttt{i5-loop-split} & 11,002.6 & 5,512.8 & 50.1\% & 103.4 \\
\texttt{i6-reduction} & 1,249.6 & 44.0 & 3.5\% & 44.8 \\
\bottomrule
\end{tabular}
\caption{TorchInductor integration costs in milliseconds, behind Figure~\ref{fig:integration-cost}. Each run pairs an instrumented and a baseline compilation in
fresh subprocesses; the capture increase is the median of the 15 paired
differences, not the difference between the two arms' medians. The percentage
is that median paired difference divided by the baseline median in the same
row. Deferred checking is a separate interval, timed at process exit.}
\label{tab:integration-cost-counts}
\end{table}

\paragraph{Versions.}
The campaign manifest pins the checker binary \texttt{witness-opt} and 380
semantic sources by \texttt{sha256}, and records the host and the dirty working
paths at freeze time, so the build used for these populations is identified by
content rather than by revision alone.
\section{Checking Backends Compared}
\label{app:backends}

Section~\ref{sec:eval-cost} states that, on identical witness queries,
Presburger has lower decision times for bounds and address correspondence,
while Z3 is faster for coverage and write uniqueness. This section gives the
protocol and results. The comparison times decision procedures on witnesses
that frontends have already constructed; it changes no frontend and no verdict
reported in the main text.

\paragraph{Protocol.}
Each query is one selected obligation of one parsed witness, and every backend
receives the same parsed witness; translation happens after witness
construction. The Presburger backend is a verbatim copy of the checker's
obligation code, whose source remains unchanged in the checker. Its
construction time is the checker's preparation step and its decision time is
the obligation function, the region timed in Section~\ref{sec:eval-cost}.
Z3 5.3.1 and cvc5 1.4.2 receive the violation query over mathematical
integers, with floor division by a positive constant encoded exactly and the
remainder encoded as \(e-c\lfloor e/c\rfloor\). Queries declare
\texttt{QF\_LIA}, or \texttt{LIA} for coverage, which retains its quantifier
alternation; the SMT side receives no enumeration, projection, or
simplification, and both solvers use default settings. Mask completeness is
encoded as the checker decides it, as an execution point \(x\in E\) with
\(F(x)\in S\) and \(\neg P(x)\); the logical-bounds direction is a separate
obligation in mask mode.

The witness file is parsed once. Each trial forks a fresh child that performs
setup, construction, and decision and times each phase; the parent stops the
child at a 30~s budget, identically for all backends. Solver libraries are
loaded in the parent before forking, one worker runs per physical core of a
single host (AMD Ryzen~7 7800X3D, 8 cores and 16 threads, 124~GB, with each
core's second thread left idle), and each child has a 16~GB address-space
limit. Each query runs seven trials, and
we take the per-query median. Timeouts and solver \texttt{UNKNOWN} outcomes
would be counted separately and never converted into runtimes; none occurred.
Parsing and process start-up are excluded for every backend. Creating a solver
context is reported separately as setup, with medians of 6.4~ms for Z3,
0.7~ms for cvc5, and none for Presburger, because a long-running checker would
pay it once.

\paragraph{Translation check.}
Before any timing, every query ran once per backend, and wherever the domain
was free of symbols and had at most \(2\cdot10^{6}\) points, an independent
evaluator using the checker's expression semantics enumerated it.
Table~\ref{tab:backend-validate} gives the results. Each counterexample is
replayed against its witness; for coverage, the recheck also confirms that no
preimage exists. Three scaling rechecks are partial: they are coverage
counterexamples at extent 65,536, whose preimage search (\(4.3\cdot10^{9}\)
points) exceeds the limit, so source-domain membership is confirmed and all
backends agree, but the absence of a preimage is not independently rechecked.
This check found two harness defects, which were fixed before timing, with the
first run retained: a quantifier over zero variables, arising for coverage on
a zero-dimensional execution domain, was rejected by both solvers, and the
coverage recheck had skipped witnesses with symbols.

\begin{table}[ht]
\centering
\small
\setlength{\tabcolsep}{3pt}
\begin{tabular}{@{}>{\raggedright\arraybackslash}p{1.75cm}rr>{\raggedright\arraybackslash}p{1.45cm}>{\raggedright\arraybackslash}p{2.0cm}@{}}
\toprule
Corpus & Queries & \shortstack{Dis-\\agree} & Brute force & Counter\-examples rechecked \\
\midrule
Census and retained & 913 & 0 & 886/886 enumerable & 77/77 per backend \\[3pt]
Scaling, originals and controls & 350 & 0 & 314/314 enumerable & 147/150 per backend; 3 partial \\
\bottomrule
\end{tabular}
\caption{Translation check. All three backends decided every query within the
budget.}
\label{tab:backend-validate}
\end{table}

\paragraph{Corpora.}
The census corpus replays the 200-case checking-cost census through its own
pipeline, stopped before verification, with upstream \texttt{mlir-opt} at the
witness-opt pin \texttt{57b5017e0102}. Its 114 witness-bearing cases carry 381
witnesses and 696 obligation queries; every replayed checker verdict matches
the archive, and 696 of the 728 latency samples behind Section~\ref{sec:eval-cost} are reproduced. The other 32 come from two \texttt{continuous-tiling}
regression-test chunks whose archived syntax the pinned parser rejects. The
retained corpus contains 116 distinct modules with 135 witnesses and 217
queries: 13 XLA fixtures, 8 IREE verifier tests, 31 MLIR bug tests replayed
through their audit commands, 63 TorchInductor captures, and one further
retained module. Its 77 violation queries are the only \texttt{INVALID}
queries in Experiment~1. The scaling corpus has 32 programs from the census
generators, pre-registered before any scaling timing, in four families:
domain extent (8 to 65,536), coordinate count (rank 1 to 6, one or two tiling
levels), piecewise tails (0 to 4 non-divisible dimensions at rank 4), and
division depth (1 to 7 nested floor-division or remainder operations).
Each scaling witness also runs as a synthetic erroneous counterpart, its last
map result plus one, applied after parsing; these are controls, not compiler
bugs.

\begin{table*}[t]
\centering
\small
\setlength{\tabcolsep}{4pt}
\begin{tabular}{@{}lrrrrrrrrr@{}}
\toprule
& & \multicolumn{3}{c}{Median decision (ms)} & \multicolumn{3}{c}{95th-percentile decision (ms)} & \multicolumn{2}{c}{Ratio to Presb.} \\
\cmidrule(lr){3-5}\cmidrule(lr){6-8}\cmidrule(lr){9-10}
Obligation & Queries & Presburger & Z3 & cvc5 & Presburger & Z3 & cvc5 & Z3 & cvc5 \\
\midrule
Logical bounds & 393 & 0.086 & 0.90 & 0.50 & 0.31 & 1.18 & 0.86 & 6.5$\times$ & 4.1$\times$ \\
Physical bounds & 127 & 0.075 & 1.03 & 0.58 & 0.12 & 1.35 & 1.02 & 13.2$\times$ & 7.1$\times$ \\
Address correspondence & 152 & 0.016 & 0.19 & 0.17 & 0.12 & 1.42 & 0.59 & 12.1$\times$ & 8.0$\times$ \\
Mask completeness & 3 & 0.17 & 0.18 & 0.14 & 0.18 & 0.18 & 0.14 & 1.2$\times$ & 0.9$\times$ \\
Write uniqueness & 116 & 1.72 & 1.29 & 1.72 & 18.0 & 1.73 & 3.21 & 0.76$\times$ & 0.91$\times$ \\
Coverage & 122 & 1.87 & 0.76 & 3.61 & 75.0 & 2.58 & 7.94 & 0.32$\times$ & 1.02$\times$ \\
\midrule
All & 913 & 0.095 & 0.90 & 0.56 & 10.6 & 1.52 & 4.43 & 4.0$\times$ & 3.4$\times$ \\
\bottomrule
\end{tabular}
\caption{Decision time by obligation on identical queries (Experiment~1),
excluding setup, construction, parsing, and start-up. Each query's time is the
median of seven trials; columns give the median and 95th percentile across
queries. The ratio is the geometric mean over queries of SMT time divided by
Presburger time, so values above one favour Presburger. All backends return
the same verdict on every query (836 \texttt{VALID}, 77 \texttt{INVALID}).}
\label{tab:backend-time}
\end{table*}

\paragraph{Experiment 1: identical witnesses.}
Across the 913 queries in Table~\ref{tab:backend-time}, Presburger has lower
decision times for logical bounds, physical bounds, and address
correspondence, with geometric-mean advantages of \(4\)--\(13\times\) over the
SMT backends. Z3 is faster for coverage and write uniqueness, while cvc5's
performance depends on the latency statistic. For coverage, cvc5 has a higher
median than Presburger (\(3.61\) versus \(1.87\)~ms) but a substantially lower
95th percentile (\(7.9\) versus \(75.0\)~ms); for write uniqueness, their
medians are equal at \(1.72\)~ms. Coverage and write uniqueness account for
Presburger's longest decision times, while the three mask-completeness queries
provide too few observations for a meaningful comparison.

Summing costs across all 913 queries without solver setup gives \(2.79\)~s for
Presburger, \(1.90\)~s for Z3, and \(1.87\)~s for cvc5. Including setup
increases the SMT totals to \(7.78\) and \(2.51\)~s, respectively, showing how
context creation changes the aggregate comparison. We also sum costs over each
witness's selected obligations to characterize the backend work required for a
complete witness. Without setup, Presburger's median, 95th-percentile, and
maximum costs are \(0.24\), \(24.1\), and \(201.8\)~ms, respectively. The
corresponding values are \(2.25\), \(10.3\), and \(11.9\)~ms for Z3, and
\(1.49\), \(13.9\), and \(28.6\)~ms for cvc5. Presburger thus has the lowest
median per-witness cost in this corpus, while both SMT backends have lower
costs at the 95th percentile and maximum.

\paragraph{Experiment 2: controlled scaling.}
The scaling experiments measure backend processing of already constructed
witnesses, excluding solver setup and frontend witness construction. Across
domain extents from 8 to 65,536, all three backends show little variation in
runtime, with Presburger taking approximately \(4.9\)~ms per program.

Increasing the number of execution coordinates has a much larger effect on
Presburger coverage. Its decision time rises through \(0.6\), \(2.3\),
\(18.7\), \(193\), \(2{,}219\), and \(25{,}360\)~ms at ranks one through six,
respectively, reaching approximately 85\% of the 30~s budget at rank six. Z3
remains near \(1\)~ms, while cvc5 reaches \(8.4\)~ms at the highest rank.
Presburger's write-uniqueness time also increases, from \(0.27\) to
\(48\)~ms, compared with \(2\) to \(4\)~ms for the SMT backends. Adding another
tiling level changes the measured cost only slightly, while varying the number
of non-divisible dimensions at rank four leaves Presburger coverage near
\(190\)~ms. Within these families, coverage cost is therefore more sensitive to
coordinate count than to the tested tail predicates.

Increasing division depth produces a different pattern when proving address
correspondence. Across the tested depths, Presburger's decision time grows from
\(0.01\) to \(27\)~ms, compared with \(0.08\) to \(136\)~ms for cvc5 and
\(0.16\) to \(1{,}296\)~ms for Z3. On the erroneous counterparts, however, both
SMT backends find a counterexample in approximately \(1\)~ms at every depth,
while Presburger takes \(28\)~ms at the greatest depth.

\paragraph{Limitations.}
Fork-per-trial execution charges each query a fresh solver context; a
persistent-context deployment would sit closer to the totals without setup.
Each solver is used in one version with its default configuration and no
tactic tuning. The scaling families come from two generators, tiled
\texttt{linalg.copy} and \texttt{memref} collapse folding, and other witness
families may scale differently. No decision reached the budget, so the results
characterize latency only.

\section{Upstream Reporting Status}
\label{app:upstream}

Table~\ref{tab:bug-results} records the filed-issue population. It counts
separately from the deduplicated bugs of the main text: one bug may produce
several reports, and a report may cover a manifestation consolidated under
another root cause.

\begin{table}[H]
\centering
\small
\setlength{\tabcolsep}{3pt}
\begin{tabular}{@{}lrrr@{}}
\toprule
Compiler & Filed & Linked fix & Not reproducing \\
\midrule
LLVM/MLIR/NVPTX & 26 & 9 & 0 \\
XLA & 7 & 2 & 1 \\
IREE & 3 & 2 & 0 \\
\midrule
Total & 36 & 13 & 1 \\
\bottomrule
\end{tabular}
\caption{Upstream status checked on 18 October 2026. Thirteen reports are
linked to identified merged fixes. One additional XLA report no longer
reproduces on the tested prerelease build, but its resolution has not been
attributed to a commit. Issue closure is recorded separately from fix status:
four of the linked fixes are merged while their issues remain open. The
artifact records the mapping between manifestations, root causes, and filed
issues. Previously reported TorchInductor bugs are counted separately.}
\label{tab:bug-results}
\end{table}

\end{document}